\documentclass[fleqn,10pt]{wlscirep}
\usepackage[utf8]{inputenc}
\usepackage[T1]{fontenc}

\usepackage{graphicx}

\usepackage{subcaption} % for subfigure
\usepackage{amsmath}    % to refer equations
\usepackage{amsthm}     % To define theorems
\usepackage{amsfonts}   % For mathematical caligrafy and symbols
\usepackage{amssymb}    % Math symbols
\usepackage{bbm}        % extension to more fonts
\usepackage{empheq}     % For equation systems labels
\usepackage{etoolbox}   % For customizing the proof environment
\usepackage{multirow}
\usepackage{cancel}     % to strickeout in equations
\usepackage[dvipsnames,svgnames]{xcolor}  % more colour fonts
\usepackage{comment}    % for big comments
\usepackage[normalem]{ulem}  % to strickeout text

\usepackage{caption}% change figure camptions size 
\newcommand{\R}{\mathbbm{R}}    % Real
\newcommand{\dd}{\mathrm{d}}    % derivative
\newcommand{\E}{\mathbb{E}}     % expectancy

\newcommand{\vect}[1]{\mathbf{#1}}  % bold for vectors
\newcommand{\KL}{\text{KL}}         % Kullback-Leibler (to be used in math environments)
\newcommand{\DKL}[2]{{D}_{\KL}\left(#1\mid \mid #2 \right)}  % KL divergence

\newtheoremstyle{vioTheorem} % Name of the style
  {\topsep}                   % Space above
  {\topsep}                   % Space below
  {\itshape}                  % Body font (italic)
  {}                          % Indent amount (no indent)
  {\bfseries\color{violet}}     % Theorem head font (bold blue)
  {.}                         % Punctuation after theorem head
  { }                         % Space after theorem head
  {\thmname{#1}\ \thmnumber{#2}\thmnote{ (#3)}} % Theorem head spec

\theoremstyle{vioTheorem}
\newtheorem*{Theorem*}{Theorem}

\newtheoremstyle{broDefinition} % Name of the style
  {\topsep}                   % Space above
  {\topsep}                   % Space below
  {\itshape}                  % Body font (italics)
  {}                          % Indent amount (no indent)
  {\bfseries\color{Sepia}}    % Theorem head font (brown)
  {.}                         % Punctuation after theorem head
  { }                         % Space after theorem head
  {\thmname{#1}\ \thmnumber{#2}\thmnote{ (#3)}} % Theorem head spec

\theoremstyle{broDefinition}
\newtheorem*{Definition*}{Definition}
\newtheoremstyle{greenObservation} % Name of the style
  {\topsep}                   % Space above
  {\topsep}                   % Space below
  {}                          % Body font (none)
  {}                          % Indent amount (no indent)
  {\bfseries\color{ForestGreen}}  % Theorem head font (bold blue)
  {.}                         % Punctuation after theorem head
  { }                         % Space after theorem head
  {\thmname{#1}\ \thmnumber{#2}\thmnote{ (#3)}} % Theorem head spec

\theoremstyle{greenObservation}
\DeclareSymbolFont{bbold}{U}{bbold}{m}{n}
\DeclareSymbolFontAlphabet{\mathbbold}{bbold}

\usepackage{hyperref}%
\hypersetup{colorlinks=true, linkcolor=blue, breaklinks=true, urlcolor=blue, citecolor=blue}

\title{Neural circuits for efficient computation of optimal actions
}

\author[1,*]{Rubén Blasco-Aguado}
\author[1,2,\dag]{Francesco Bullo}
\author[3,\dag]{Giovanni Russo}
\affil[1]{Department of Modeling and Engineering Risk and Complexity, Scuola Superiore Meridionale, Naples, Italy}
\affil[2]{Department of Mechanical Engineering, University of California Santa Barbara, Santa Barbara, CA, USA}
\affil[3]{Department of Information and Electrical Engineering and Applied Mathematics, University of Salerno, Salerno, Italy}
\affil[$\dag$]{These authors contributed equally}
\affil[*]{r.blascoaguado@ssmeridionale.it}

\begin{abstract}

Efficient computation of optimal actions in challenging, dynamic environments is a hallmark of natural intelligence, requiring uncertainty to be processed across multiple levels. Current models of decision-making in the brain can explain several behavioral phenomena, including flexible reuse of temporally abstract representations of future events and predicting specific quantifiable biases. However, we lack a complete, realistic account of the neural circuits delivering the underlying computations. Here we introduce a biologically grounded architecture that supports these behavioral phenomena. We propose a neural circuit that combines recurrent interactions among neurons with nonlinear computations within individual dendrites. Our circuit not only recovers replanning and adaptation in changing environments predicted by established decision-making models, but also directly links the resolution of ambiguous dilemmas with longer decision times and different energy landscapes. Contrary to previous results, our model performs stochastic sampling without requiring divisive normalization mechanisms or encoding explicit probability distributions. These results may inform the design of artificial agents and, at a perhaps more fundamental level, advance our understanding of how humans and other animals replan and adapt in unpredictable environments.

\end{abstract}

\begin{document}

\maketitle
%\linenumbers % Number each line

\thispagestyle{empty}

\begin{figure}
    \centering
    \includegraphics[width=0.95\linewidth]{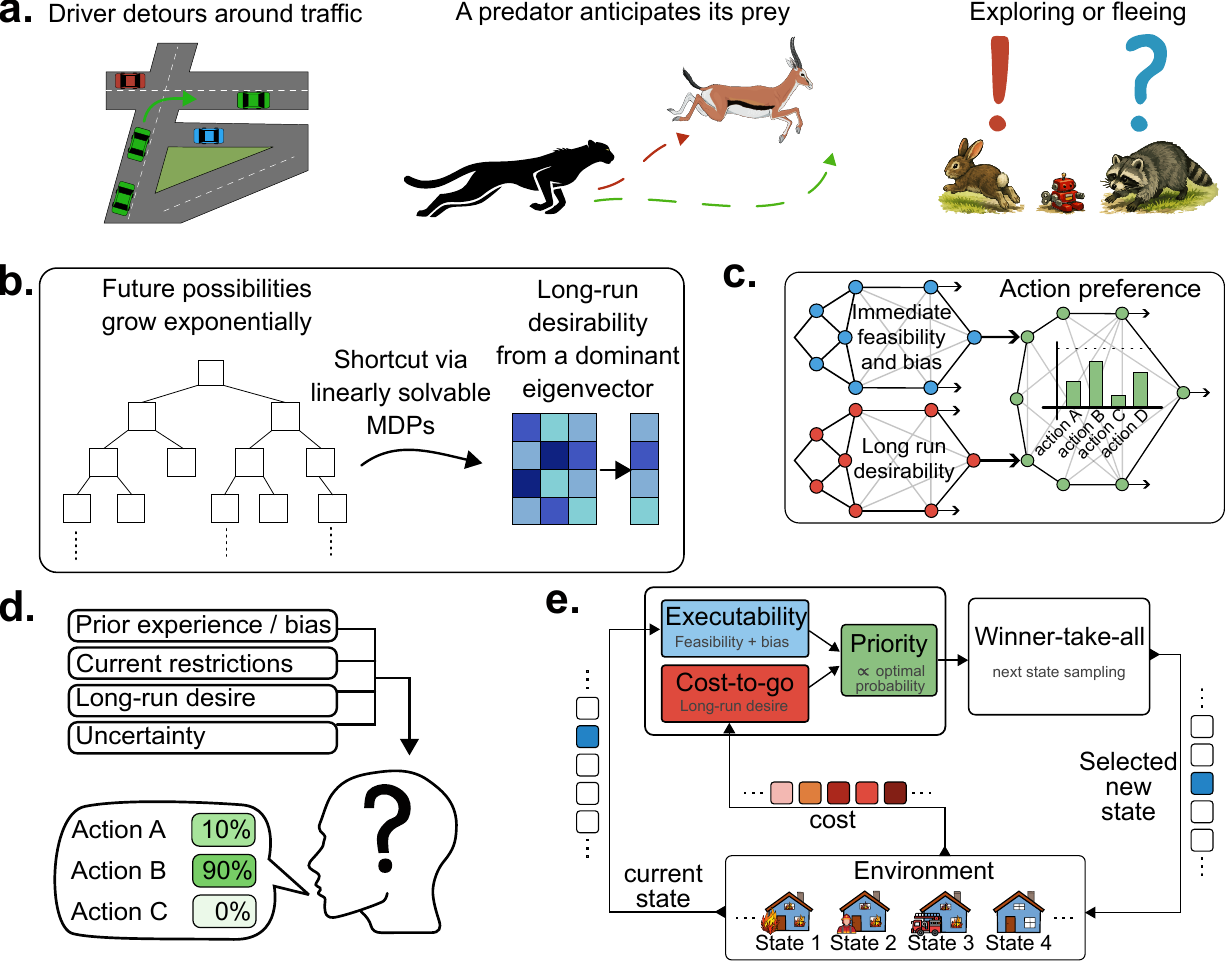}
    \caption{\textbf{From flexible behavior to a biologically grounded neural architecture for probabilistic decision-making.}
    \textbf{a.} Adaptive behavior requires combining predictions about future outcomes with previous experience and current environmental constraints. Examples include a driver who missed the highway exit and needs to reroute and find a new path from a new unexpected location; a predator that must anticipate the chaotic future trajectory of its prey and estimate its future most likely position; or a wild animal that decides whether to approach or avoid novelty, balancing between the possibility of a future reward or the risk of a punishment.
    \textbf{b.} In sequential decision-making, explicitly considering all possible future trajectories becomes increasingly costly as the planning horizon grows. A linearly solvable Markov decision process is a formulation where the long-run desirability is obtained as the dominant eigenvector of the cost-weighted transition matrix. 
    \textbf{c.} In sequential decision-making, each choice combines two complementary sources of information: long-run desirability, representing the future value of states, and immediate feasibility and bias, representing which transitions are currently possible and favored by prior tendencies. Their combination determines the relative preference for possible actions.
    \textbf{d.} A central open question is how biological neural circuits could jointly represent prior experience, current restrictions, long-term predictions and uncertainty, and transform these quantities into a stochastic action without requiring a centralized controller or explicit probability normalization.
    \textbf{e.} We address this question by proposing a neural architecture composed of four interconnected subcircuits. The executability circuit represents immediately feasible transitions and passive-dynamics biases; the cost-to-go circuit computes long-run desirability; the priority circuit combines both signals into an unnormalized quantity proportional to the optimal transition probability; and the winner-take-all circuit converts these priorities into a sampled next state. The selected transition changes the agent's state in the environment, closing the perception–decision–action loop.
    }
    \label{fig:Intro}
\end{figure}

\section*{Introduction}
Natural intelligence is remarkably flexible: animals can reuse what they already know, transfer it to unfamiliar situations, and adapt their behavior within moments when circumstances change \cite{JF_PB_GO_ML:10, CP-DBC:19}. A driver reroutes around unexpected traffic, a predator anticipates where its prey may flee, and an animal encountering a novel object decides whether to approach or retreat\cite{HS_SG:15, JX_MGS_JCB_AL_LM:24} (Fig.~\ref{fig:Intro}a). Such behavior (which remains challenging for artificial systems) depends on more than an immediate reaction to sensory input\cite{DK_AP:04, RR_DB:99, WJM_MJ:14}; it requires long-run predictions about possible risks and rewards, together with the ability to revise those predictions when the environment changes. These choices are also shaped by previous experience and inherited predispositions, producing systematic biases toward novelty or familiarity, such as neophilia and neophobia\cite{RG_CM:01, RG:03, AG_DG:14}. Many computational theories therefore describe the brain not as a deterministic decision device, but as a system that represents uncertainty through probabilities and selects actions stochastically\cite{WM_JB_PL_AP:06, MJ_AM:06, AP_JB_WM_PL:13}. On this view, flexible behavior emerges from a continuous negotiation between using what is known and examining what may be more rewarding or more dangerous\cite{PP_ND:21, ER_IM_MB_SG_ND:17}. Understanding how biological systems achieve this balance is both a neuroscientific and an engineering challenge: it may reveal the mechanisms of adaptive behavior while providing new principles for building artificial agents that do not need to relearn every problem from scratch.\\

The same tension between anticipation, habit, and exploration lies at the heart of control engineering\cite{DB_JT:95, DB:05, HL_YY_RZ_GP_WM:26}. Sequential decision problems are commonly described through Markov decision processes, in which an agent observes its state, acts on the environment, transitions to a new state, and receives a cost or reward\cite{PG_MR_RW:14}. The Bellman equation formalizes how an optimal decision should account not only for its immediate consequences, but also for the chain of consequences that may follow\cite{HK_VG_MO:12, PP_ND:21}. Yet considering every possible future trajectory quickly becomes intractable, because the number of alternatives grows exponentially with the planning horizon. Linearly solvable Markov decision processes (LSMDP), introduced by Todorov\cite{ET:06, ET:07, ET:09}, offer an efficient and insightful way around this difficulty. In LSMDP, approximation techniques like dynamic programming\cite{DB_JT:95, DB:05} are not required to solve the non-linear complexity of the Bellman equation because it turns the Bellman equation into the computation of the dominant eigenvector of a matrix (Fig.~\ref{fig:Intro}b). The resulting policy combines a long-run measure of which states are desirable with a reference or passive dynamics that captures which transitions are feasible, habitual or preferred. This mathematical separation between future value and prior tendency closely mirrors the behavioral distinction between goal-directed planning and experience-dependent bias\cite{PG_MR_RW:14, ET:07, ET:09} (Fig.~\ref{fig:Intro}c). LSMDPs also resonate with the free-energy principle, according to which adaptive systems use perception and action to reduce the mismatch, or expected surprise, between their predictions and the states they encounter\cite{KF:05, KF_JK_LH:06, KF:10, KF_TF_FR_PS_JO_GP:16, TP_GP_KF:22, KF_LDC_NS_CH_KU_GP_AG_TP:23, AS_HJ_KF_GR:25}.\\

A mathematical account of what an optimal agent should do, however, is not yet a biologically grounded account of how a brain does it. Existing theories explain important pieces of flexible behavior, including long-horizon planning, the reuse of previously learned representations, context-sensitive biases, and stochastic action selection\cite{MBW_NL_M:25, PP_ND:21}. What remains unclear is how these elements could be implemented together by a realistic neural circuit\cite{MN_TD_PS_RA_TF_CC_MW_RD_OH:18, PO_DB:13, RM_PC_MS_KS_RD_KF:13, KD:08} Fig.~\ref{fig:Intro}d. Such a circuit would need to construct long-term predictions, incorporate experience-dependent biases, encode action preferences as probabilistic quantities, and sample a concrete action from them\cite{JB_JT:93, MU_JM:01, BS_SS_JH_IK:22}. Ideally, it would also need to do so without relying on a central controller, globally available signals, or biologically burdensome normalization operations\cite{CP-DBC:19, BL_TU_JT_SG:16}. Closing this gap would connect three levels of explanation that are often studied separately: the behavior of animals in uncertain environments, the mathematical principles of optimal control, and the cellular mechanisms through which brains generate decisions. It would also turn biological flexibility from an inspiration for artificial intelligence into a mechanistic design principle.\\

Here, we introduce a biologically grounded neural architecture that implements optimal decision-making according to a linearly solvable Markov decision process (LSMDP) Fig.~\ref{fig:Intro}e. The architecture divides the computation among four subcircuits, each with a distinct and interpretable role. A \emph{cost-to-go subcircuit} computes the desirability of each state, providing a representation of future costs and rewards, and accounting for long-run planning. An \emph{executability subcircuit} represents which transitions are currently possible and how strongly prior experience or passive dynamics bias the agent toward them. A \emph{priority subcircuit} combines desirability and executability into a quantity proportional to the optimal action probabilities. Finally, a \emph{winner-take-all subcircuit} selects and (in the presence of perturbations and finite decision times) samples an action directly from these priorities. 
Two components are particularly significant. The cost-to-go circuit provides a neural mechanism for calculating the dominant eigenvector of a non-symmetric matrix, a computation that has remained difficult to reconcile with biologically plausible network dynamics. The winner-take-all circuit, in turn, follows gradient-descent dynamics that can be interpreted as energy minimization. Its convergence time gives the model a natural temporal dimension: when one action is clearly preferable, competition is resolved quickly, whereas alternatives with similar priority produce longer deliberation. 
Because all four subcircuits are dynamical systems with established convergence properties, the architecture specifies not only which quantities an optimal agent requires, but also how stable neural interactions can compute them over time. 
In navigation experiments, the same neural architecture reproduces experience-dependent tendencies resembling neophilia and neophobia, while supporting replanning when goals, environmental costs, or available paths change.\\

These computations are implemented under explicit biologically inspired constraints. All state variables remain non-negative and can therefore be interpreted as neural firing rates; information is transmitted through local connections rather than through a global normalization signal; and excitatory and inhibitory interactions obey Dale’s principle: exclusive excitatory or inhibitory interactions but not both simultaneously. Crucially, the multiplicative operations required by the control problem are implemented through nonlinear dendritic computation. In the proposed sigma–pi units, inputs are combined multiplicatively within dendritic branches and then summed at the soma\cite{DR_GH_JM:86, BM_CK:90, BM:93}. Nonlinear dendritic integration is therefore not introduced arbitrarily as an auxiliary biological detail; it rather emerges directly from the structure of the optimal-control computation. The architecture thus provides a concrete example of how dendrites may expand the computational repertoire of recurrent neural circuits\cite{JH:82, JH:84, DR_GH_RW:86, ML_MH:05}, allowing them to combine predictions, constraints, and prior biases within individual cells.\\

Together, these results suggest that planning and flexible action selection in animals can emerge from a combination of long-run prediction and previous experience in a unique neural circuit. Moreover, the same proposed neural circuit could explain different animal behaviors by using a probabilistic representation of the environment that does not require divisive normalization; it is driven by the neurons converging to the minimum of an energy function. The resulting framework offers an upfront realization of probabilistic theories of the brain, that can hopefully help in the future design of artificial agents that adapt and reuse knowledge more as animals do. Finally, the detailed biological characteristics (local excitation and inhibition, nonlinear dendritic integration and recurrent interactions) could also contribute to a better understanding of how humans and other animals replan, adjust their behavior, and make decisions in uncertain and changing environments.

\begin{figure}[ht]
    \centering
    \includegraphics[width=0.95\linewidth]{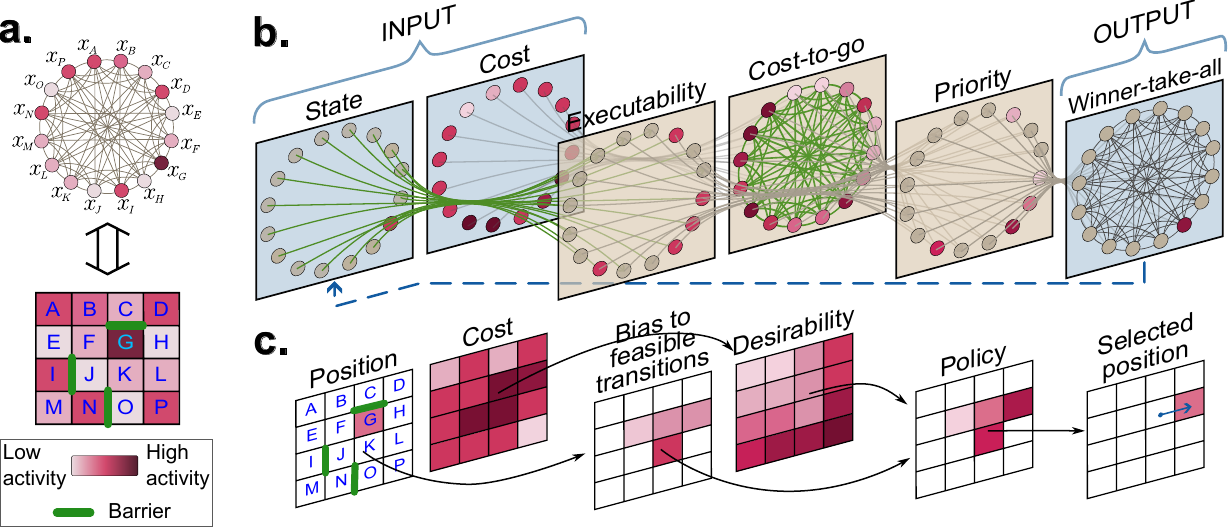}
    \caption{\textbf{Overview of the proposed neural circuit and its cognitive representation of the environment.} As an example, let the agent be in square G of a $4\times4$ grid and decide where to move next based on the cost associated with each position.
    \textbf{a}, The proposed neural architecture has four subcircuits, each with one neuron corresponding to a different discrete spatial location (A–P) of the grid environment. The neural units are shown in a circle for visual convenience. More active neurons are represented with a darker red color. A green wall in the grid prevents transitions between states C-G, I-J and N-O.
    \textbf{b}, Schematic of the model architecture with two inputs, three hidden-layer subcircuits and one output subcircuit. The feedforward executability subcircuit receives the current state as input and represents the allowed transitions and the bias of the passive dynamics. The cost input is fed into the recurrent cost-to-go subcircuit, which computes the expected future costs. In both circuits, the green-colored synapses are weighted by the passive dynamics matrix. The priority subcircuit integrates cost-to-go and executability signals in a feedforward manner and returns the non-normalized optimal policy. The final output comes from a recurrent winner-take-all subcircuit, which selects the action with the largest priority (see Methods). The cost-to-go and WTA subcircuits' interneurons were omitted for simplicity.
    \textbf{c}, Functional cognitive interpretation of the subcircuits in the $4\times4$ grid. The executability subcircuit constrains feasible transitions and biases the agent towards cell K. In other words, from the position G, the agent can only move left, right, down, or remain (it cannot go up because there is a barrier blocking that transition), and has a default preference towards going down. Meanwhile, the cost-to-go encodes the long-term planning in terms of the desirability of moving to each location, with a clear preference for going to the bottom-right corner because it has a small cost. The priority subcircuit combines the short-term bias (executability) and long-term planning (desirability) to define an action preference. In this example, the agent has similar preferences between moving right and down. Finally, the WTA subcircuit implements action selection and decides to go right.}
    \label{fig:GridAndCircuits}
\end{figure}

\section*{Results}

\subsection*{The model}

We formalize a general sequential decision-making problem (like the ones introduced in Fig.~\ref{fig:Intro}a) as an agent moving in a discrete state space $\mathcal{S}$ over an infinite time horizon. Each state $s$ has a cost $q(s)$. The agent seeks to minimize the cumulated cost over its future trajectory. Importantly, in this formulation the agent does not choose an action; instead, it directly controls the probability of transitioning from its current state to each possible next state. We denote this controlled transition distribution by \(\pi(\,\cdot\,|s)\) and refer to it as the policy. For example, for an agent moving in a grid environment, the states are the cells of the grid, the cost makes some cells more desirable than others, and the policy expresses the probability of moving to a new position from the current cell (Fig.~\ref{fig:GridAndCircuits}a).\\

The probabilistic formulation of the brain that motivates our model separates two natural behavioral influences: what the agent would prefer to do and what it is already predisposed to do. The latter is represented by a reference transition distribution \(p(\,\cdot|s)\), known as the passive dynamics. Rather than allowing the agent to reshape these transition probabilities without constraint, deviations from the passive dynamics incur a cost (or loss). The one-step loss is  
\[\ell\left(s,\,\pi(\,\cdot\,|\,s)\right) = q(s) + \DKL{\pi(\,\cdot\,|s)}{p(\,\cdot\,|s)}\] 
where \(D_\KL\) denotes the Kullback-Leibler divergence\cite{SK_RL:51}. The first term favors states with low intrinsic cost, whereas the second biases decisions toward the agent's pre-existing transition tendencies. In this sense, the passive dynamics provide a mathematical representation of the biases and prior experience. In the grid world example, the passive dynamics can encode basic physical constraints—such as the impossibility of crossing a wall—but also asymmetric tendencies, such as a force pushing the agent in one direction or a previously learned route that has become habitual (Fig.~\ref{fig:GridAndCircuits}c). A transition that strongly departs from these tendencies remains possible, but it must be sufficiently advantageous to compensate for the cost of departing from the default behavior.\\

Choosing only according to the immediate loss function, however, would not be sufficient for adaptive behavior. The agent must account for the long-run consequences of its choices. In linearly solvable Markov decision processes (LSMDPs)\cite{ET:06, ET:09}, these consequences are represented through the \textit{desirability} function $z$, which assigns a higher value \(z_i\) to states \(s_i\) with lower expected future cost. The desirability function is obtained from the dominant eigenvector of a cost-weighted passive-dynamics matrix (see Methods). This transformation replaces the nonlinear Bellman optimization with a linear eigenvalue problem, making the problem linearly solvable and avoiding the explicit enumeration of future trajectories\cite{ET:09, PG_MR_RW:14}.\\

The resulting optimal policy brings together these two ingredients: long-run desirability and pre-existing transition bias. If the agent is currently in state \(\bar{s}\), the optimal probability of transitioning to \(s_i\) is
\begin{equation}\label{eq: op policy  softmax}
    \pi(s_i|\bar{s}) = {p(s_i|\bar{s})\,z_i}/{\sum\limits_{s_j\in\mathcal{S}}p(s_j|\bar{s})\,z_j}
\end{equation}
A state is therefore likely to be selected only when it is both desirable in the long run and accessible or favored under the passive dynamics. In the grid world, a low-cost cell on the opposite side of a wall may be highly desirable but cannot be reached in a single transition; conversely, an easily accessible neighboring state may receive little probability if it leads toward an unfavorable region. The policy therefore expresses, in a single probabilistic quantity, the balance between future goals and present constraints that underlies flexible behavior (Fig.~\ref{fig:GridAndCircuits}a).\\

Our goal is to show how these abstract quantities can be implemented by a biologically grounded neural architecture that can solve several decision-making problems.
The architecture we propose is organized into four connected neural subcircuits: the executability, the cost-to-go and the priority subcircuits for computing the policy, and a winner-take-all subcircuit for state transition selection. 
Continuing with the grid-world example illustrated in Fig.\ref{fig:GridAndCircuits}a, each grid cell (or state) has an associated neuron in every subcircuit. Depending on the subcircuit, each neuron's activity represents a different quantity: desire, transition bias, or priority. At each decision step, the circuit receives a cost vector (represented by another set of neurons) defined over all states and a one-hot vector encoding the agent's current cell or state (Fig.~\ref{fig:GridAndCircuits}b). 
The cost-to-go subcircuit transforms the cost input into long-run desirability; in parallel, the executability subcircuit uses the current state and passive dynamics to represent which transitions are presently available and how strongly they are biased. The priority subcircuit combines these signals and represents the numerator \(p(s_i|\bar{s})z_i\) of the optimal policy, avoiding explicitly normalizing the distributions. Finally, the winner-take-all circuit converts these relative priorities into a particular next-state selection. 
In spatial navigation, these state-indexed neural populations can be interpreted as cognitive-map-like representations of ``where the agent is" and ``how much it appreciates each state" to ``where it could and would prefer to go" (see Fig.~\ref{fig:GridAndCircuits}c).\\

The architecture is constructed so that these computations admit a direct biological interpretation. 
All dynamical variables are non-negative and can therefore be associated with neural activities or firing rates (see Methods). 
This way, positive terms in the dynamics correspond to excitatory interactions, whereas negative terms correspond to inhibitory interactions. Each neuron follows Dale's rule, where a neuron either excites or inhibits other neurons, but not both. 
Moreover, the computations required by the architecture involve primarily sums and products, allowing multiplicative interactions to be interpreted through gain modulation and nonlinear dendritic processing rather than through less biologically transparent operations such as explicit logarithms and exponentiations within the neural dynamics (see Sup. Inf. Figure~1).\\

Remarkably, the architecture is not only interpretable biologically but also well defined as a dynamical system.
For each fixed state and cost inputs, its dynamics admit a unique asymptotically stable equilibrium, so that the neural activity converges independently of the initial conditions. The upstream subcircuits converge to the numerator of the optimal policy, after which the WTA subcircuit converts this representation into a selected state transition. 
This dynamical formulation also introduces time into the decision process: convergence is not instantaneous, and the time required for the circuit to settle provides a natural candidate for decision time. As we show below, this becomes behaviorally meaningful when alternatives have similar priority, because competition between them takes longer to resolve.

\subsection*{Executability neurons encode feasible and biased transitions}

The executability subcircuit represents the agent's immediate possibilities: given its current state, it identifies which states can be reached next and how strongly each of those transitions is favored by the passive dynamics. It therefore provides the short-timescale counterpart to the long-run planning performed by the cost-to-go circuit. As illustrated in Fig.~\ref{fig:GridAndCircuits}b, the subcircuit receives the agent's current state as input and transforms it into a distributed representation over possible next states. A state that cannot be reached receives no activity, whereas among the reachable states, larger activity reflects a stronger pre-existing tendency to make that transition. Thus, executability captures both physical feasibility and the bias encoded by the passive dynamics.\\

The grid world in Fig.~\ref{fig:GridAndCircuits}c provides an intuitive example. Suppose the agent currently occupies the G cell of the grid. Only neighboring locations permitted by the transition structure should influence the next decision: a cell separated by a wall, for instance, should not compete with an adjacent accessible cell. At the same time, not all feasible transitions need be equally likely. The passive dynamics assigns a stronger weight to going down, representing previously acquired tendencies. The resulting executability pattern therefore answers two closely related questions: where can the agent go immediately, and, among those possibilities, where is it already biased to go? This is the first of the two ingredients that will later determine the priority of each transition.\\

In more detail, the Executability subcircuit is a feedforward circuit, where we represent the current state by a one-hot input vector \(\vect{s}\), such that \(s_j=1\) when the agent occupies state \(j\) and \(s_j=0\) otherwise. The activity \(e_i\) of executability neuron \(i\) evolves according to

\begin{equation}\label{eq: executability}
    \dot{e}_i = -e_i + \sum_{j\in\mathcal{S}} p_{ji}\,s_j \ \ \ \ \ \forall i\in\mathcal{S} %\hspace{1cm} \dot{\vect{e}} = -\vect{e} + P^\top \vect{s}.
\end{equation}

\noindent where $p_{ij}$ is the passive-dynamics weight associated with the transition from state \(j\) to \(i\).\\

The equation has a simple neural interpretation. The first term, \(-e_i\), represents the intrinsic decay of neuronal activity: in the absence of input, the executability neuron returns to zero. The second term carries information about the agent's current state through synapses weighted by the passive dynamics \(p_{ji}\). Because \(\vect{s}\) is one-hot, only the synapses originating from the currently occupied state contribute at a given decision step. If the transition from the current state \(j\) to state \(i\) is impossible, then \(p_{ji}=0\), which means that neuron \(j\) is not connected to neuron \(i\) and the latter remains inactive. If the transition is possible, its equilibrium activity is proportional to \(p_{ji}\), so differences in the passive dynamics are directly expressed as differences in executability. In this way, the same synaptic weights encode both whether a transition is available and how strongly the system is biased toward it.\\
 
Since this is a linear dynamics, convergence is exponentially fast to \(P^\top\vect{s}\), providing a rapidly computed representation of the states immediately reachable from the current position. Because inaccessible states remain silent, they are not propagated to the downstream priority and action-selection circuits. Beyond its computational interpretation, this gating may also be advantageous biologically: a circuit need not spend neural resources evaluating choices that cannot occur in the first place.

\subsection*{Cost-to-go neurons encode long-term desirability}\label{sec:Cost-to-go}

The cost-to-go subcircuit provides the long-term component of the decision process. Whereas the executability circuit describes what can be done now, the cost-to-go subcircuit represents where it is advantageous to go in the long run. It receives the full vector of state costs as input and returns the desirability vector \(\vect{z}=(z_1,z_2,\dots)\), a transformed representation of the expected future cost associated with every state (Fig~\ref{fig:GridAndCircuits}b). 
States leading to lower long-term cost acquire greater desirability and consequently exert a stronger influence on subsequent decisions. The cost-to-go circuit therefore implements the planning component of the architecture: rather than responding only to immediate costs, it integrates the consequences of transitions extending into the future. The state with greatest desirability can consequently be interpreted as the agent's current target, or long-run preferred state.\\

Again, the grid world example of Fig.~\ref{fig:GridAndCircuits}c makes this distinction concrete. The closest neighboring cells are not the best place to move toward: a locally inexpensive transition may ultimately lead into a costly region, whereas another direction may open a route toward the goal. The state with the largest desirability (cell P in the bottom-right) can be interpreted as the target state, but the circuit represents more than the target alone: it encodes a graded landscape of long-run preferences over all states. Executability answers whether a particular next step can presently occur; desirability evaluates where states lie within the longer-term structure of the problem. These two representations are calculated independently and are combined only later, in the priority circuit.\\

Computing such a long-horizon representation requires a different circuit architecture. Rather than being feedforward, the cost-to-go subcircuit is recurrent: the cost-to-go neurons excite one another through synaptic connections weighted by the passive dynamics \(p_{ij}\), while an inhibitory interneuron \(z_0\) provides feedback that stabilizes the overall network activity. Again, \(p_{ij}=0\) means neuron \(i\) does not interact with neuron \(j\). Crucially, the distinction from the executability circuit is not that the two use different passive dynamics (they use the same transition structure, shown in green in Figure~\ref{fig:GridAndCircuits}b) but that they use it differently. Executability only activates the column of transitions associated with the current state because its one-hot state input gates all other possibilities. The cost-to-go circuit, by contrast, recursively combines all transitions encoded by the passive-dynamics matrix, allowing information about future states to propagate through the recurrent network. In this sense, the passive dynamics is a common transition model that supports two different computations: immediate feasibility in one circuit and long-horizon prediction in the other.\\

Explicitly, the neural activity of neuron $i$, denoted \(z_i\), together with the activity \(z_0\) of the inhibitory interneuron, evolves according to

\begin{subequations} \label{eq:Cost-to-go_Net}
  \begin{empheq}[left=\empheqlbrace]{align}
    \dot{z}_i = & \sum\limits_{j\in\mathcal{S}} \exp\{-c_i\}p_{ij}z_j - \mu(z_0-1)z_i & \forall i\in\mathcal{S} \label{eq:CostNN_a} \\
    \tau_z \dot{z}_0 = & -z_0 + \sum\limits_{j\in\mathcal{S}} z_j^2 & \tau_z>0,\ \mu>0.\label{eq:CostNN_b}
  \end{empheq}
\end{subequations}

Eq.~\eqref{eq:CostNN_a} models a neural circuit in which neuron $i$ receives recurrent excitatory inputs $z_j$ from other cost-to-go neurons, with synapses weighted by the passive dynamics $p_{ij}$. 
The cost input \(c_i\) modulates the gain of neuron \(i\) through the factor \(\exp(-c_i)\), so that higher costs reduce the effective recurrent excitation received by that unit, lowering its desirability. Unlike in the executability subcircuit, this computation is not restricted to transitions leaving the agent's present state; recurrent activity propagates through the entire transition graph, allowing the network to encode consequences extending beyond the next step.\\

The second term in Eq.~\eqref{eq:CostNN_a} can be divided into two addends. \(+\mu z_i\) represents a self excitation, and \(-\mu z_0z_i\) the combined activity of the cost-to-go neuron \(z_i\) and the inhibitory interneuron \(z_0\), with synaptic weight \(\mu\). The interneuron, whose dynamics are described by Eq.~\eqref{eq:CostNN_b}, pools the squared activity of the cost-to-go population and feeds inhibition back to it. This feedback counteracts the recurrent excitation among the \(z_i\) neurons and prevents their activity from growing without bound. The parameter \(\tau_z\) determines the timescale of the interneuron, which converges exponentially fast with rate \(1/\tau_z\). When the interneuron evolves on a faster timescale, it rapidly regulates the overall network activity, after which the relative activities of the cost-to-go neurons settle into their long-term representation. Remarkably, the cost-to-go subcircuit will remain in the same configuration unless the cost input changes, which means the agent does not need to calculate the desire after every state transition, only when new costs are detected.\\

The computational significance of this equilibrium is particularly important: at convergence, the pattern of cost-to-go activity \(\vect{z}\) corresponds to the dominant eigenvector of the cost-weighted passive-dynamics matrix \(EP\), where \(E=\mathrm{diag}(\exp(-c_i))\) and \(P=(p_{ij})\) is the passive dynamics matrix (see Methods). 
This result is relevant beyond the specific control problem considered here because \(EP\) is generally non-symmetric. 
This extends previous neural models for which eigenvector computation of non-symmetric matrices has remained inconclusive\cite{EO:82}. 
The cost-to-go subcircuit provides a concrete recurrent mechanism for performing this computation while retaining the biological inspiration. Here, that eigenvector represents the agent's long-run desirability landscape; more generally, it can form a recurrent motif for other brain functionalities that require eigenvector computation, including inferring trends from limited data \cite{CS_JS:16}, extracting latent structure \cite{AC_RU:92}, and reconstructing memories from incomplete or noisy inputs \cite{SB_GB_FB_SZ:25}.\\

\begin{figure}
    \centering
    \includegraphics[width=0.95\linewidth]{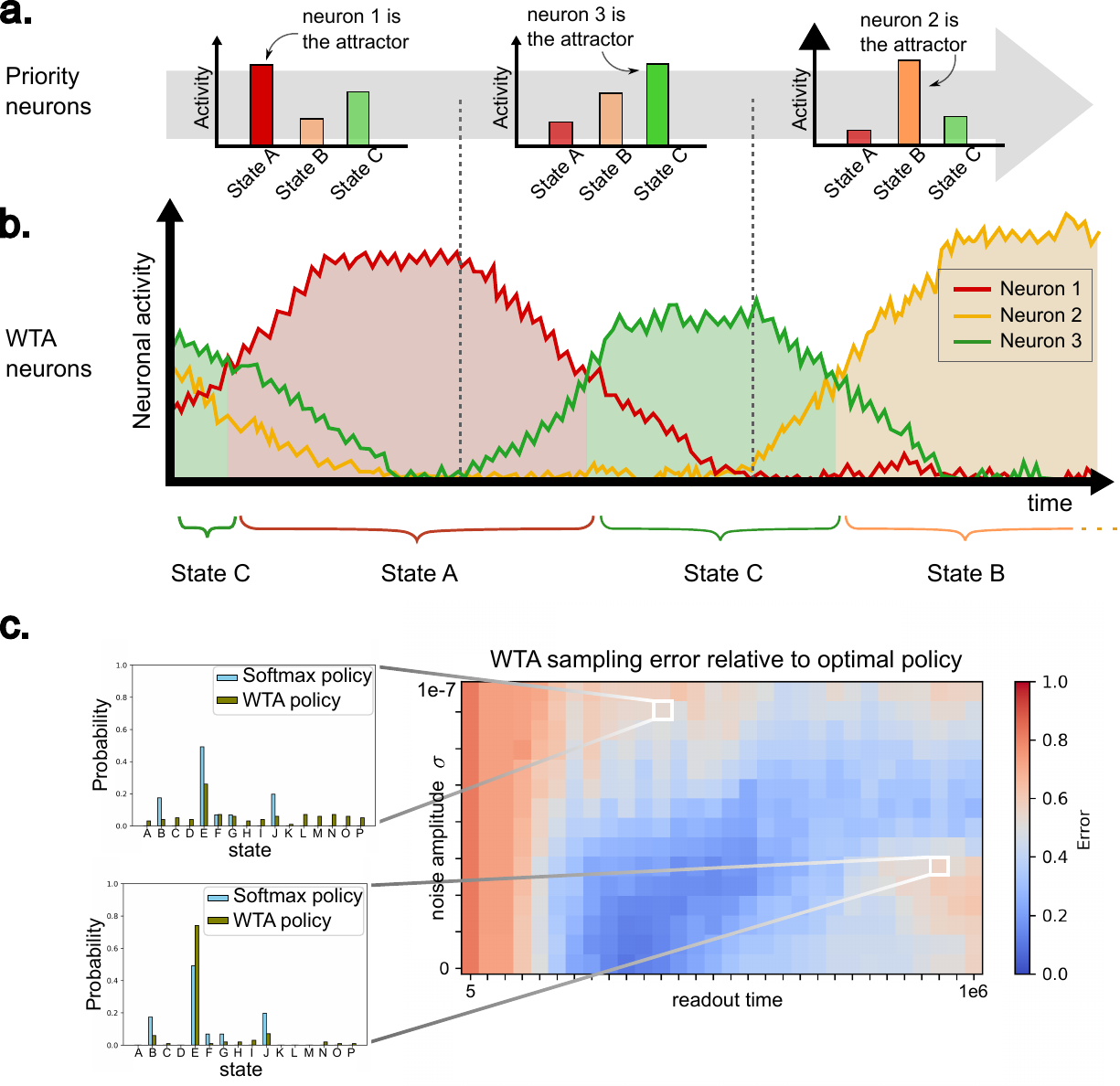}
    \caption{\textbf{State transition selection from unnormalized priorities through noisy winner-take-all (WTA) dynamics.} 
    \textbf{a.} 
    Priority neurons encode the numerator of the optimal policy of Eq.~\eqref{eq: op policy  softmax}, and therefore represent action preferences without explicit divisive normalization. Their activities provide the inputs to the winner-take-all (WTA) subcircuit. This example consists of a three-state system with three priority neurons and three corresponding WTA neurons. At any time, the priority neuron with the largest activity determines the attractor of the deterministic WTA dynamics; as the priority dynamics evolve, the identity of this attractor can change before the priorities reach equilibrium, where neuron 2 is the most active. 
    \textbf{b.} 
    In the absence of noise, the WTA circuit converges toward a one-hot activity vector in which only the neuron receiving the largest priority input remains active. Consequently, sufficiently late readout selects the transition with maximal priority (neuron 2, corresponding to state B), whereas earlier readout can select a lower-priority transition because competition has not yet been fully resolved. Stochastic perturbations further modulate this competition. 
    \textbf{c.} 
    To allow random state transition selection, we combined early readout time and noise in the WTA subcircuit. Very early readout or large perturbations produce weakly priority-dependent choices, whereas long readout times or very small perturbations increasingly favor the maximal-priority transition. 
    The heatmap compares the state transition selected from the WTA subcircuit with the optimal softmax policy (Eq.~\eqref{eqn:optimal_KL_policy}), when the agent is in the state F of the \(4\times4\) grid-world of Experiments 1 and 2. 
    Each point of the heatmap was calculated by sampling 100 state transitions from the WTA circuit at the indicated noise amplitude and readout time. We normalized the results to form a probability distribution (dark green in the insets). We measured the error with respect to the softmax policy (light blue in the insets) by using the Euclidean norm. 
    The dark blue points of the heatmap show that selecting a state transition using the WTA subcircuit (at those combinations of noise and readout times) approximates sampling a state transition from the optimal softmax distribution.
    }
    \label{fig:PrioWTAAction}
\end{figure}

\subsection*{Priority neurons combine long-term desirability with immediate executability}

The priority subcircuit brings together the two complementary representations computed upstream. The cost-to-go circuit describes where the agent should prefer to go in the long run, whereas the executability circuit describes where the agent can go next and how its previous tendencies bias those transitions. As shown in Fig.~\ref{fig:GridAndCircuits}b, the priority circuit merges these signals state by state, producing a representation of how strongly each possible next transition should influence the current decision. In this sense, priority is the point at which long-term planning becomes conditioned on the agent's immediate circumstances. 
An alternative interpretation is that executability neurons gate the long-term signal produced by cost-to-go neurons. A state may be highly desirable, but if it cannot be reached from the agent's current position, the corresponding executability activity is zero and its desirability is prevented from propagating further. Conversely, among feasible transitions, differences in the passive dynamics modulate each desirability signal. Thus, the circuit does not ask simply which state is best, but which currently available transition most effectively advances the long-term plan.\\

The grid world in Fig.~\ref{fig:GridAndCircuits}c illustrates this operation. Suppose a location near the goal has high desirability but is separated from the agent by a wall, like cell C. Its cost-to-go neuron may be strongly active, because the state is valuable in the long run, but its executability neuron is silent from the current position. Its priority is consequently zero. A neighboring cell with somewhat lower desirability, by contrast, can acquire high priority if it is accessible and provides a route toward the desirable region, like cell H. Priority therefore embeds long-horizon planning into the local geometry and biases of the current decision.\\

The circuit implements this operation through feedforward dynamics. Denoting the activity of priority neuron \(i\) by \(x_i\):

\begin{equation}\label{eq:priority}
    \dot{x}_i=-x_i+z_i\,e_i \ \ \ \ \ \forall i\in\mathcal{S}.
\end{equation}

The first term, \(-x_i\) provides the natural decay of activity in the absence of activation. The second term multiplicatively combines the two inputs associated with the same state \(i\): the desirability \(z_i\), encoding the long-run plan, and the executability \(e_i\), encoding the currently feasible transitions and the passive-dynamics bias. 
This multiplication provides the gating operation described above; even if a state has high desirability, an infeasible transition will yield \(e_i=0\), causing the corresponding priority activity to decay to zero. If the transition is feasible, its priority increases jointly with its long-term desirability and with the strength of its bias under the passive dynamics.\\

Because the dynamics are linear for fixed \(z_i\) and \(e_i\), priority activity converges exponentially fast to \(z_i\,e_i\). 
For an agent occupying state \(\bar{s}\), the executability equilibrium satisfies \(e_i=p(s_i|\bar{s})\), therefore the priority equilibrium is \(z_i\,p(s_i|\bar{s})\), 
which is the numerator of the optimal policy.
This unnormalized representation is an important feature of the architecture. Explicitly computing the denominator of the policy would require divisive normalization across the population, a mechanism whose implementation may demand global information and has been studied recently\cite{MC_DH:11, JB_PL_AP:11, KL_MK_PG:13, DH_KZ:20}. Our architecture does not require this operation.\\

The priority subcircuit therefore marks the end of the control computation. At this point, long-term value, current feasibility, and prior biases have been combined into a quantity proportional to the optimal transition probability. What remains is a different computational problem: turning this distributed representation into a concrete behavioral choice. In other words, it remains to sample a state transition based on their priority. This is the role of the winner-take-all subcircuit.

\subsection*{Winner-take-all dynamics convert priorities into decisions}\label{sec:WTA}

The winner-take-all (WTA) subcircuit forms the final stage of the architecture. It receives the unnormalized priority vector \(\vect{x}\) and converts it into the selection of a single next state (Fig.~\ref{fig:GridAndCircuits}b). Whereas the preceding circuits compute how strongly each transition should be favored, the WTA circuit implements the act of decision-making itself. In its deterministic form, the WTA selects the transition with the largest priority; but when noise perturbations and finite decision times are included, it can instead produce stochastic selections whose empirical distribution resembles the optimal probabilistic policy (Fig.~\ref{fig:PrioWTAAction}).\\

In the grid-world example of Fig.~\ref{fig:GridAndCircuits}c, the cells H and K have similar priority. These activities encode their relative preference, but the agent ultimately can only occupy one state. The WTA circuit resolves this competition and chooses cell H because it has a larger priority.\\

The WTA collects the priority as input and returns a one-hot vector indicating the selected next state. Denoting the activity of WTA neuron \(i\) by \(y_i\) and the activity of the inhibitory interneuron by \(y_0\), the dynamics are 

\begin{subequations} \label{eq:WTA}
  \begin{empheq}[left=\empheqlbrace]{align}
    \dot{y}_i = & y_i(\alpha x_i - y_0) & \forall i\in\mathcal{S} \label{eq:WTA_a} \\
    \tau_y\,\dot{y}_0= & -y_0 + \sum_{j\in\mathcal{S}} y_j^2&  \alpha,\,\tau_y>0. \label{eq:WTA_b}
  \end{empheq}
\end{subequations}

Eq.~\eqref{eq:WTA_a} represents how each unit \(y_i\) receives excitatory input from the corresponding priority unit \(x_i\) weighted by \(\alpha\) and an inhibitory input from the interneuron \(y_0\). 
Both inputs are multiplicatively gated by the neuron's own activity \(y_i\). 
As a consequence, a neuron receiving relatively large priority input remains active, while neurons receiving weaker priority progressively lose the competition.\\

Eq.~\eqref{eq:WTA_b} describes the dynamics of the interneuron $y_0$, which pools the squared activity of the WTA population and sends inhibition back to every WTA neuron. Its dynamics closely resemble those of the cost-to-go interneuron, but its functional role is stronger. 
In the cost-to-go circuit, feedback inhibition prevents recurrent excitation from growing without bound while preserving a distributed pattern of activity. In the WTA circuit, inhibition drives competitive exclusion: at deterministic convergence, only the neuron associated with the largest priority remains active.\\

\begin{figure}
    \centering
    \includegraphics[width=0.95\linewidth]{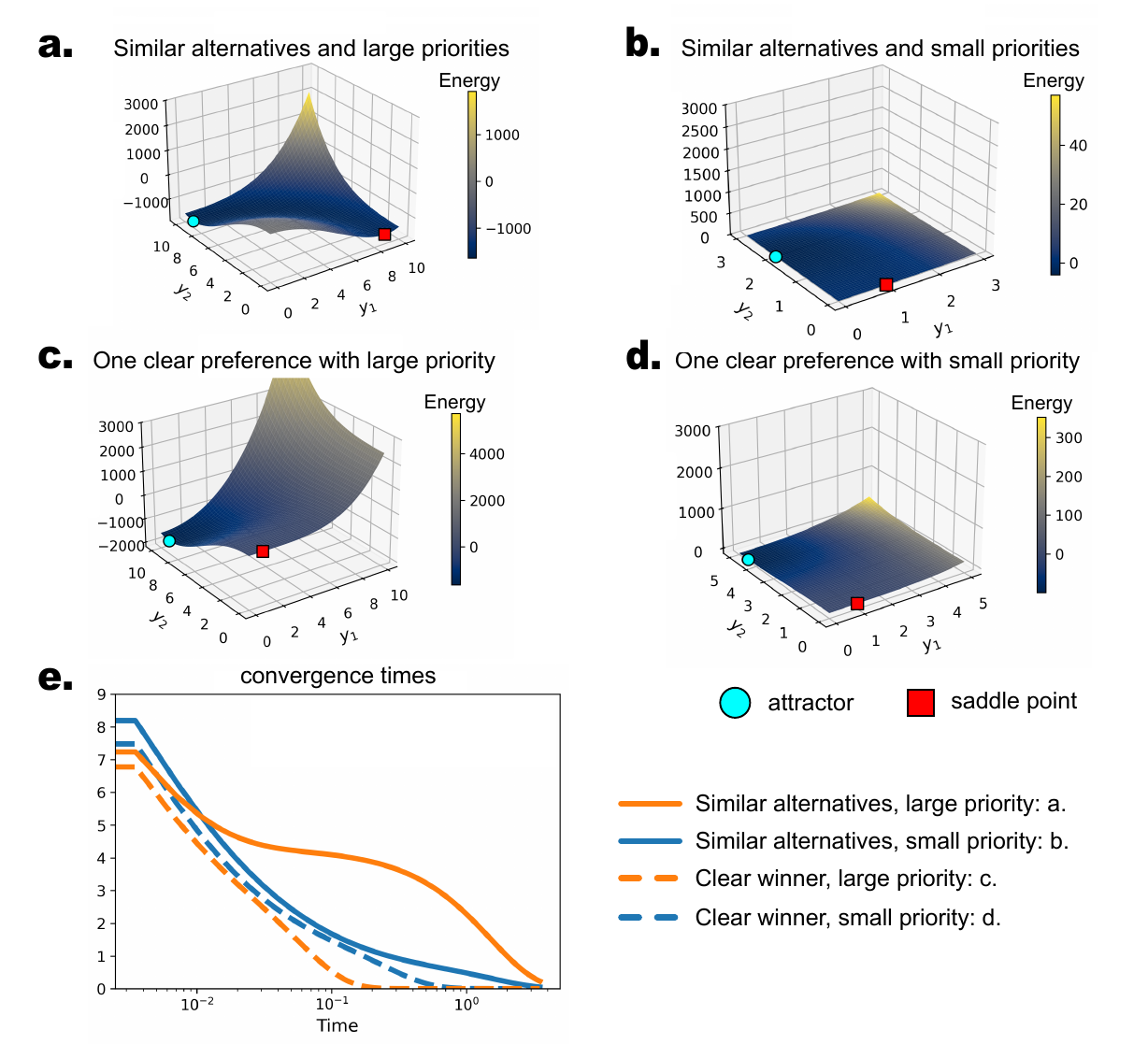}
    \caption{
    \textbf{The WTA subcircuit is a gradient descent dynamical system whose stable equilibrium corresponds to the minimum of an energy landscape.} Here, we consider a two-neuron WTA subcircuit (\(y_1\), \(y_2\)), with \(\alpha=1\), and plot its energy landscape described by equation~\eqref{eq: wta energy}. The cyan circle denotes the stable attractor, corresponding to the selected transition, whereas the red square denotes a saddle point. The priority activities $x_1$ and $x_2$ reshape the energy landscape and it is their difference what determines how rapidly competition is resolved. 
    \textbf{a.} With large and similar priorities (\(x_1=78\), \(x_2=81\)), both alternatives are strongly represented but weakly differentiated. A trajectory can remain transiently close to the saddle point before reaching the stable attractor, resulting in a long settling time. Behaviorally, the agent may firstly prefer state 1 before the competition is ultimately resolved in favor of state 2. 
    \textbf{b.} With small and similar priorities (\(x_1=1\), \(x_2=4\)), neither transition (\(y_1\), \(y_2\))  is strongly favored. Competition is again weakly resolved and trajectories may pass near the saddle point before converging to the attractor; resulting in relatively long settling times. 
    \textbf{c.} With strongly separated priorities ($x_1=1,\ x_2=81$), \(y_2\) is clearly favored. The energy landscape drives the trajectory rapidly toward the attractor, resulting in faster convergence and shorter decision time. 
    \textbf{d.} When priority \(x_2\) is larger than \(x_1\) but has a smaller magnitude than in panel c, the WTA neuron \(y_2\) is still favored, but with less energy. Convergence and decision times are consequently slower. 
    \textbf{e.} WTA convergence time provides a candidate measure of agent's decision time. Clearly favored alternatives converge rapidly (dashed lines), whereas similar alternatives take longer to resolve (solid lines). The two similar-alternative conditions (panels a. and b.) have the same priority gap and therefore the same asymptotic convergence rate. Their transient dynamics, however, differ: when both priorities are large (solid orange), trajectories can remain near the saddle region for longer before reaching the attractor. The agent would prefer one alternative for longer time before deciding for the largest-priority one. Thus, identical asymptotic convergence rates can nevertheless produce different early-time decision dynamics.}
    \label{fig:energyMaps}
\end{figure}

Remarkably, the WTA dynamics can be expressed as a gradient-descent system \(\dot{\vect{y}}=-\nabla E_\vect{x}(\vect{y})\), with energy functional
\begin{equation}\label{eq: wta energy}
E(\vect{y}):= -\frac{\alpha}{2}\|\vect{y}\|^2_X+\frac{1}{4}\|\vect{y}\|^4,
\end{equation}
where \(\|\vect{y}\|_X^2 := \sum_{i=1}^Ny_i^2x_i\). Thus, action selection corresponds to converging to the minimum of an energy landscape shaped by the priorities (Fig.~\ref{fig:energyMaps}a-d). Neurons with much larger priority create steeper landscapes (Fig.~\ref{fig:energyMaps}a and c), while low-priority neurons create flatter landscapes (Fig.~\ref{fig:energyMaps}b and d). Importantly, the convergence time is not as much related to the energy level as to the difference between the energy of the neurons, as we will discuss in the next subsection. In summary, the decision process can therefore be interpreted not only as neural competition, but also as energy minimization.\\

By design, an agent that has this WTA circuit would always choose the highest priority transition; however, this is not always realistic. To allow stochastic choices when multiple options have similar priority, we studied the effect of noise perturbations on the neural dynamics, as specified in Methods. The perturbation displaces the equilibrium point, enabling the agent to occasionally select lower-priority transitions. 
In addition, when the action is read out before full convergence by selecting the most active WTA unit, the agent may also select lower-priority transitions (as shown in Fig.~\ref{fig:PrioWTAAction}a-b). Combining noise and early readout times, the empirical distribution of selected transitions resembles the optimal softmax distribution (Eq.~\eqref{eq: op policy  softmax}). In other words, in every state of every environment, there is a sweet spot where a specific pair of noise and early readout makes the agent behave optimally (as shown in the dark blue points of Fig.~\ref{fig:PrioWTAAction}c).
\\

In summary, our WTA subcircuit provides a biologically motivated mechanism for stochastic sampling from the priority inputs, without requiring normalizing it first. 
Longer settling times push the circuit toward selection of the highest-priority alternative, while earlier readout and stronger noise perturbations increase variability and random choices. The right combination of noise perturbation and early readout makes the WTA mirror a sampling from the optimal policy. The early readout times could represent how long the agent is allowed to deliberate before making a choice, as we will detail in the next subsection.

\subsection*{Convergence times relate to decision dilemmas}

A central feature of decision-making is that not all choices are resolved equally quickly. When one alternative is clearly preferable, a decision can be made rapidly; when several alternatives are similarly attractive, deliberation typically takes longer. In our architecture, this distinction emerges directly from the dynamics of the winner-take-all circuit. Because a decision corresponds to the WTA population settling toward one of its attractors, the convergence time of the circuit provides a natural candidate for decision time.\\

The key quantity controlling this timescale is the separation between the priority signals competing for selection. Let \(x_i\) denote the largest priority input. The WTA dynamics converge exponentially fast with rate

\begin{equation}\label{eq:conv_rate_WTA}
\min\{\,\alpha|x_i-x_j|\,:j\neq i\}
\end{equation}

Thus, the time required to reach a decision is determined by the closest competitor to the preferred alternative. When one transition has substantially greater priority than all others, the gap \( |x_i-x_j| \) is large, and the corresponding WTA neuron rapidly suppresses its competitors. In contrast, when two alternatives have similar priorities, this gap becomes small, and competition is resolved more slowly. The model therefore predicts longer decision times for ambiguous choices, without requiring an additional mechanism for estimating decision difficulty.\\

The same expression also distinguishes between having a clear good option and choosing among generally unattractive alternatives. Priority combines the desirability of a future state with its immediate executability. For example, when every accessible state has high expected future cost, the priority to go to any state will be low. Consequently, the absolute differences between priority inputs can also become small, reducing the convergence rate of the WTA dynamics. The circuit therefore predicts prolonged decision times not only when two alternatives are similarly attractive, but also when none of the available alternatives is particularly good. In both cases, longer deliberation emerges from weaker separation between the competing neural representations.\\

This result provides a temporal interpretation of the priority representation introduced above. Priority not only determines which transition is eventually selected; its structure also determines how quickly that selection is reached. A strongly differentiated priority landscape produces rapid commitment, whereas a flat or weak landscape produces prolonged competition. Because the WTA dynamics can be read out before full convergence, this settling time also interacts naturally with stochastic action selection: early decisions are more susceptible to perturbations and can select lower-priority alternatives, whereas longer deliberation progressively favors the highest-priority transition.\\

The cost-to-go circuit has a different convergence structure because it solves a different computational problem. Rather than resolving competition between individual alternatives, its recurrent dynamics construct the long-term desirability landscape by converging toward the dominant eigenvector of the cost-weighted passive-dynamics matrix \(EP\). If \(\lambda\) is its dominant eigenvalue and \(r\) is the norm of the equilibrium point, the exponential convergence rate is
\( \min\left\{\mu\,r^2, \ \min\{\lambda-\operatorname{Re}(\gamma)\ |\ \gamma\mbox{ is an eigenvalue of }EP\}\right\}\). 
Two processes therefore limit how quickly the long-term representation is established. The term \(\mu r^2\) governs convergence of the overall activity magnitude, whereas the spectral gap between the dominant eigenvalue and the remaining eigenvalues controls how rapidly the population aligns with the correct desirability pattern. The slower of these processes determines the convergence of the cost-to-go circuit.\\

Together, these convergence results reveal two distinct temporal processes within the architecture. The cost-to-go dynamics determine how rapidly a stable long-term representation of future desirability can be formed, whereas the WTA dynamics determine how rapidly the circuit can commit to one action given that representation. The latter provides the more direct behavioral prediction: decision time emerges from the competition between action priorities and becomes longer precisely when the decision itself is less clearly resolved.

\begin{figure}
    \centering
    \includegraphics[width=0.95\linewidth]{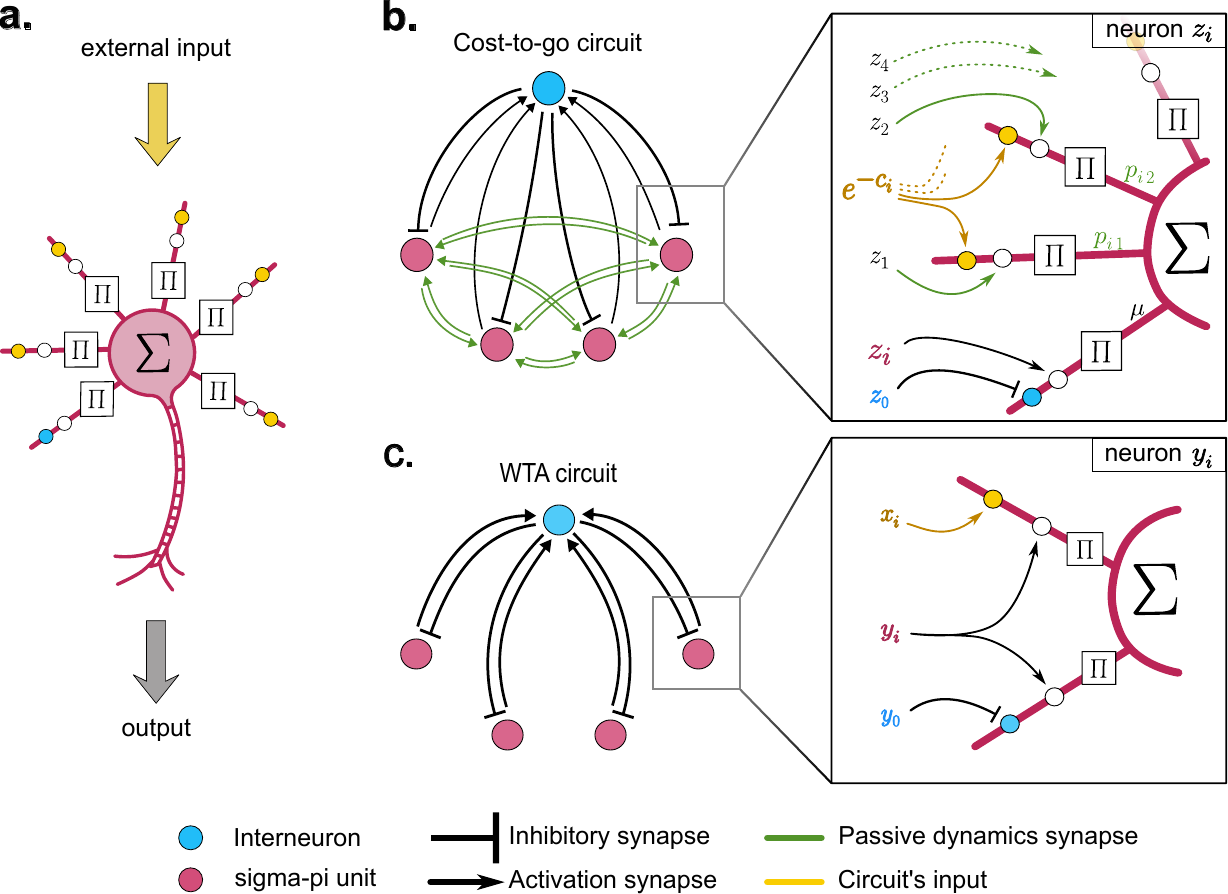}
    \caption{\textbf{Sigma-pi units model the cost-to-go and winner-take-all neurons}. Both the cost-to-go and the WTA subcircuits have an inhibitory interneuron that controls the competition among the neurons. Inhibition and excitation are modeled as sums and rests in the soma, but previously, multiplicative gain modulation happens in the dendrites. Thus, sigma-pi units suggest that the neuron non-linearities are an effect in the dendrites and not in the main body of the cell. \textbf{a.} In a sigma–pi unit, each dendrite gathers the inputs it receives by multiplication. The total input from all dendrites is collected in the soma as a sum (Eq.~\eqref{eq:CostNN_a} and~\eqref{eq:WTA_a}). \textbf{b.} 
    In the cost-to-go subcircuit, the sigma-pi units of Eq.~\eqref{eq:CostNN_a} are connected by recurrent synapses weighted by the passive dynamics (green). Each neuron receives a cost input (yellow) that modulates the gain of all except one dendrite. Only one dendrite receives inhibition from the interneuron $z_0$ (blue).
    \textbf{c.} In the winner-take-all (WTA) circuit, the sigma–pi units of Eq.~\eqref{eq:WTA_a} have two dendrites. One dendrite receives the external input $x_i$ (yellow), coming from the priority circuit. The other dendrite receives the inhibitory signal from the interneuron $y_0$ (blue). In both circuits, an inhibitory interneuron (blue) stabilizes network activity by providing global feedback inhibition.
    }
    \label{fig:sigma-pi}
\end{figure}

\subsection*{Sigma–pi units provide a dendritic implementation of the circuit nonlinearities}

The preceding subcircuits described how long-term desirability, immediate executability, and action selection can emerge from neural population dynamics. In this section we explain the biological implementation at the level of the individual neuron. While additive excitation and inhibition can be naturally interpreted through synaptic inputs, the cost-to-go and winner-take-all subcircuits also require multiplicative interactions between neurons. We therefore ask whether these nonlinear operations can be mapped onto known neuronal mechanisms rather than treated as abstract mathematical operations.\\
 
Experimental and theoretical studies have shown that dendrites can combine synaptic inputs nonlinearly, substantially expanding the computations available to individual neurons. Sigma–pi units provide a computational description of this idea: inputs arriving at the same dendritic branch interact multiplicatively, while the outputs of different branches are summed at the soma (Fig.~\ref{fig:sigma-pi}a)\cite{DR_GH_JM:86, BM:93, BM_CK:90, PP_BM:01}. Thus, the soma retains the familiar additive integration of neuronal inputs, whereas multiplicative gain modulation is delegated to the dendritic tree.
Importantly, sigma–pi units are not introduced here as an additional mechanism to make the architecture biologically plausible. Rather, their computational structure closely matches the nonlinearities that already emerge from the dynamics of the control problem.\\

In the cost-to-go subcircuit, each neuron \(z_i\) can be represented by a sigma–pi unit whose dendritic branches implement the terms of Eq.~\eqref{eq:CostNN_a} (Fig.~\ref{fig:sigma-pi}b). The neuron contains one branch associated with each other cost-to-go neuron and an additional branch receiving inhibitory feedback. On each recurrent branch, the activity \(z_j\) arriving from another cost-to-go neuron is combined with the passive-dynamics weight \(p_{ij}\) and the cost-dependent input \(\exp{-c_i}\) (first addends in 
Eq.~\eqref{eq:CostNN_a}). The resulting products are then summed at the soma. In this way, the cost input is the same in every dendrite that receives activation signals. Thus, the cost-dependent modulation affects all the activation dendrites with the same intensity. In other words, a small cost input will generate a large activity gain on neuron \(z_i\), translating into a great desire to transition to state \(i\). 
A separate dendritic branch implements the inhibitory term of the dynamics by combining the activity of the inhibitory interneuron \(z_0\) with the activity \(z_i\) of the neuron itself (last term in Eq.~\eqref{eq:CostNN_a}). This multiplicative feedback counterbalances recurrent excitation and stabilizes the neuron's activity.\\

The same principle applies to the winner-take-all subcircuit, although its dendritic organization is substantially simpler. Each WTA neuron \(y_i\) requires only two multiplicative branches, independently of the number of states in the environment (Fig.~\ref{fig:sigma-pi}c). One branch combines the neuron's own activity with the excitatory priority input \(x_i\) and synaptic weight \(\alpha\); whereas the other combines the neuron's own activity with inhibition from the shared interneuron \(y_0\). Their integration at the soma implements the sum of Eq.~\eqref{eq:WTA_a}. As in the mathematical model, the balance between these two branches determines whether the neuron amplifies its activity or is totally suppressed during competition.\\

The cost-to-go and WTA circuits therefore use the same cellular computational principle for two different population-level functions. In the cost-to-go circuit, nonlinear dendritic interactions support the propagation and stabilization of a distributed long-term desirability representation. In the WTA circuit, they support competition and the selection of a single action.
This is because, although both the Cost-to-go and WTA networks rely on inhibitory interneurons to mediate competition, they differ in architecture. In the Cost-to-go network, units activate each other in addition to driving the inhibitory interneuron, whereas in the WTA network, competition is purely mediated through the interneuron.\\

More broadly, our contribution is not the sigma–pi model itself, but a circuit-level use case for nonlinear dendritic computation. The mathematical structure of the decision problem generates multiplicative interactions; sigma–pi neurons provide a biologically motivated way of realizing those interactions; and, when embedded across recurrent populations, they support computations ranging from long-term planning to action selection. In this sense, dendritic nonlinearities are not merely a microscopic detail of the architecture. They provide a possible bridge between the mathematical operations required for probabilistic decision-making and the cellular mechanisms available to biological neural circuits.

\subsection*{The neural architecture models attraction and repulsion for unknown states, and replanning in grid-world navigation tasks.}

We next use a simple \(4\times4\) grid world to examine how the different computational components of the architecture shape behavior when the agent's knowledge or environment changes. The agent is a virtual mouse moving iteratively according to the neural circuit. 
An episode begins with the agent in the upper-left state A and ends when it reaches the zero-cost state. An experiment consists of the repetition of six episodes. 
The simplicity of the task is a desired feature that allows us to study each parameter (cost, transition constraints, prior biases, and action selection) independently in each experiment. The objective is to study the quantities represented by the neural subcircuits accordingly: the cost-to-go circuit represents long-term desirability across the grid, executability identifies locally available transitions, priority combines these signals into an optimal preference and the winner-take-all selects the largest priority neuron as the new state transition.\\

The agent is restricted to transition to adjacent grid locations (up, down, left or right), including the possibility of remaining in the current state (Fig.~\ref{fig:experiments12}a). The allowed transitions are in concordance with the passive dynamics that, unless otherwise stated, assign equal probability to all feasible transitions from each state. In other words, the agent has no intrinsic bias to move in any particular direction.\\

In each experiment, the agent assumes the cost of each state and passive dynamics that prevent it from moving to non-adjacent cells. Essentially, the virtual mouse (the agent) has its own internal representation of the environment, encoded in the cost vector \(\vect{c}\) and the passive dynamics matrix \(P\). The agent updates the values of \(\vect{c}\) and \(P\) from direct observations of the locally accessible states (the top, bottom, left and right cells of its current state). These updated quantities are sufficient for the neural dynamics to recompute the desirability and priority representations; no separate policy-learning process is required (see Methods). 
To simplify the analysis, the agent always selects the state transition with the highest priority. Put it another way, we did not consider noise perturbations and we allowed the neural circuit to fully converge.\\

These experiments show how the agent could reuse information when solving the same task across episodes, saving time and energy. 
Once the environment has been fully learned, the agent's internal model matches the real environment, meaning that the cost vector and passive dynamics matrix remain unchanged. Consequently, the cost-to-go circuit converges to the same equilibrium point on every state transition. This means the cost-to-go neurons, which encode the desire or long-term plan, will remain with the same level of activity. The main quantity that changes from one transition to the next is the activity of the executability subcircuit, which depends on the agent's current state and suppresses transitions to infeasible states. These suggest that the virtual mouse could save energy because it does not have to adapt its long-run plan.

\subsubsection*{Prior expectations bias visitation of unknown states}

\begin{figure}
    \centering
    \includegraphics[width=0.95\linewidth]{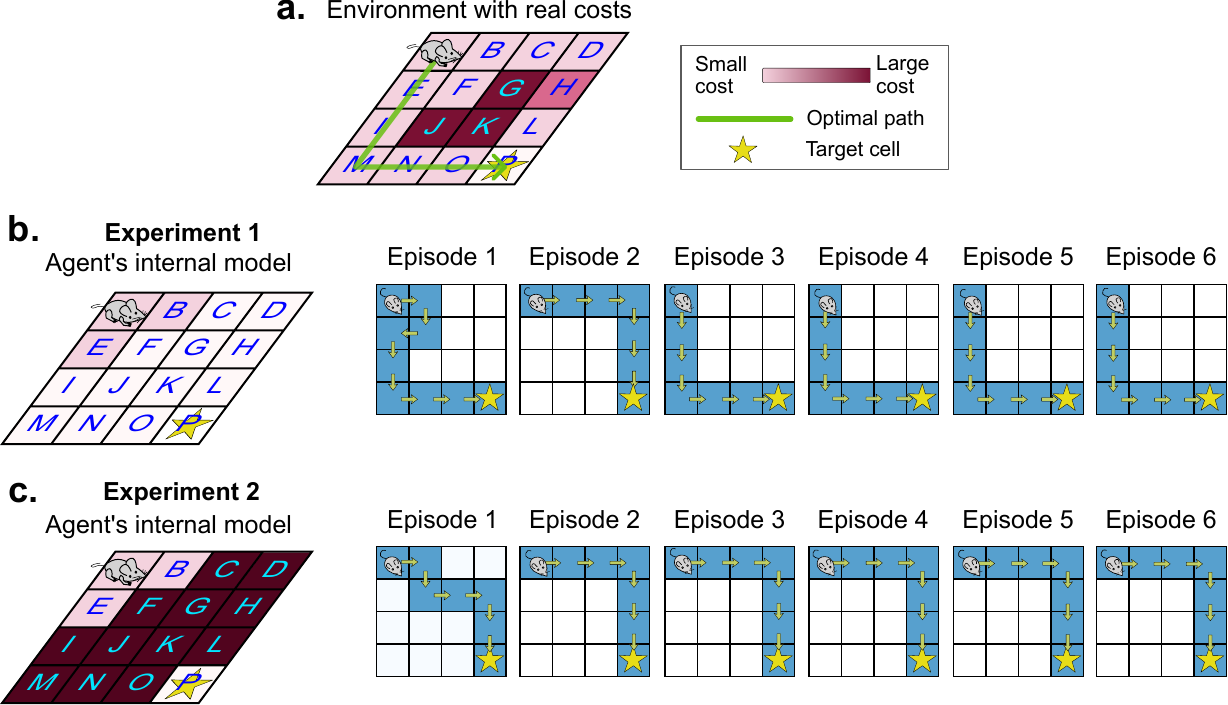}
    \caption{ \textbf{Navigation under optimistic and pessimistic cost estimates.}
    \textbf{a.} \(4\times4\) grid-world environment used in Experiments 1 and 2. The agent starts at state A and aims to reach the zero-cost target state P. Magenta colors indicate true costs, and the green trajectory shows the optimal path under the true cost structure. Passive dynamics allow transitions to adjacent states, including the option to remain in the same state, with equal probability. The agent updates its cost estimation by direct observation of the states it visits (and of the adjacent cells: up, down, left and right), adapting its internal model (cost and passive dynamics) as it interacts with the environment. 
    \textbf{b.} Experiment 1: optimistic initialization. The agent initially assigns zero cost to the unknown states, corresponding to high desirability. This promotes visits to unknown cells during the first two episodes. 
    Once the entire environment has been revealed, the virtual mouse always selects the optimal path, mimicking the behavior of neophilic animals. 
    \textbf{c.} Experiment 2: pessimistic initialization. Unknown states are initially assigned a high cost, corresponding to low desirability. This discourages curiosity and biases the agent toward known low-cost states. Nevertheless, the agent has enough desire to reach the zero-cost target cell, so it moves towards the goal by crossing high-cost cells in the first episode. In subsequent episodes, the agent prefers to reach the goal cell following the known path rather than visiting new cells, mimicking a neophobic behavior. 
    }
    \label{fig:experiments12}
\end{figure}

Experiments 1 and 2 examine how prior cost expectations about unknown states bias navigation. In both experiments, the agent is a virtual mouse moving in the exact same $4\times4$ grid (Fig.~\ref{fig:experiments12}a); nevertheless, in each experiment the mouse initially estimates the costs of each cell differently. In Experiment 1, unknown states are assigned low cost, making them highly desirable and increasing the tendency to visit them. In Experiment 2, unknown states are assigned high cost, reducing their desirability and favoring transitions through already known regions. 
As the virtual mouse navigates the grid and observes the real cost of each cell, it updates its long-term plan, prioritizing visiting certain cells over others as it moves.\\

These two experiments provide a convenient way to study how prior expectations about unfamiliar states can bias behavior without changing the circuit architecture. 
The results suggest that the same neural circuit is capable of modeling both neophilia (pursuit of new things) and neophobia (fear or rejection of novelty)\cite{RG_CM:01, RG:03, AG_DG:14} in animals.\\

In Experiment 1, the virtual mouse expects no cost in every cell of the grid. Under this optimistic initialization, unknown states have high desirability, so the virtual mouse is intrinsically biased toward visiting them. For this reason, during the first episode, the agent follows a long and costly trajectory towards the goal. In the second episode, the mouse visits cells it has not observed in the first episode, behaving like a neophilic animal. Finally, once the entire environment has been revealed, the virtual mouse follows the optimal path towards the goal cell (Fig.~\ref{fig:experiments12}b).\\

In Experiment 2, assigning a high cost to unknown states produces the opposite bias. Unknown states become less desirable, and transitions through familiar low-cost regions are favored. The virtual mouse behaves more neophobically, preferring to avoid new states.\\

In the first episode, the simulated mouse prefers to remain in the known cells of the grid, but the desire of the target cell is strong enough to prioritize transitions through high-cost states. In the second and following episodes, the mouse does not update its long-term plan. It prefers to follow the revealed path, even if it is not optimal, rather than visiting unknown cells (Fig.~\ref{fig:experiments12}c).\\

Together, Experiments 1 and 2 show that the tendency to visit unknown states depends on the cost the agent assigns to them, but not on the neuronal circuit itself. These results suggest that opposite tendencies such as neophilia and neophobia could emerge from the same neural network, depending only on the agent's prior estimates of the unknown states.\\

\subsubsection*{Replanning and detouring after changes in desirability or executability}

\begin{figure}
    \centering
    \includegraphics[width=0.95\linewidth]{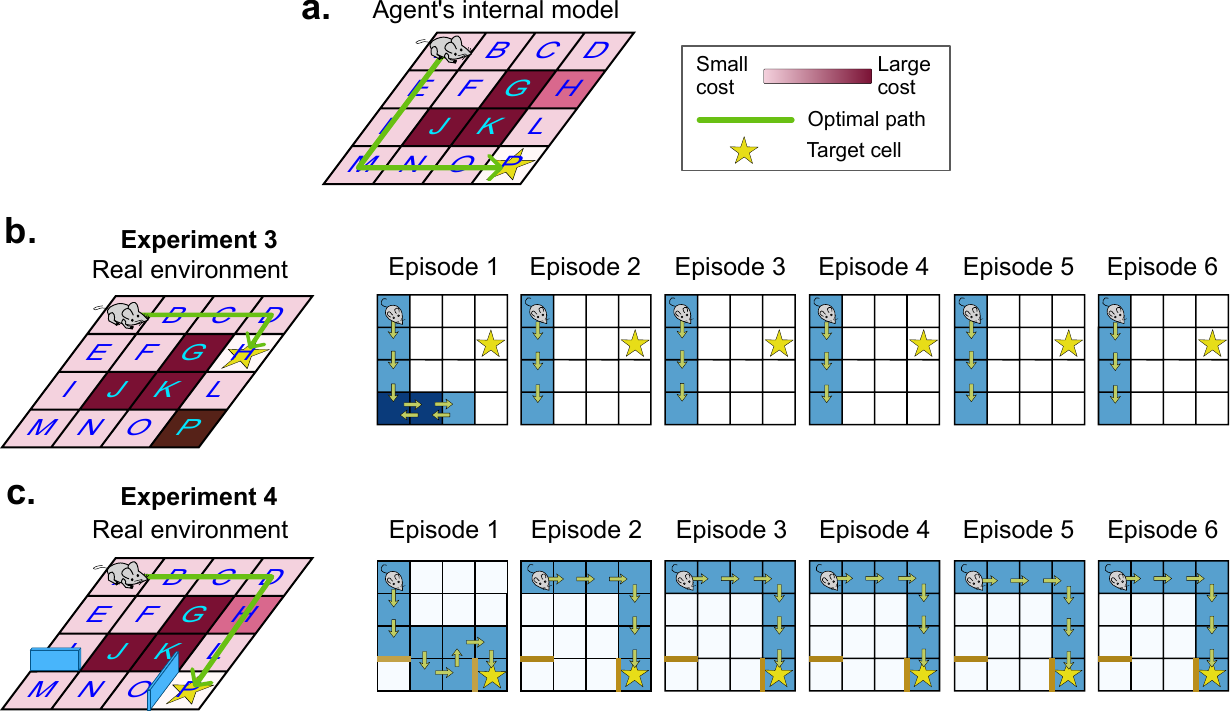}
    \caption{ \textbf{Replanning after changes in costs or passive dynamics.}
    \textbf{a.} Expected \(4\times4\) grid-world environment by the agent. The agent starts at state A and initially expects the zero-cost target to be located at state P. Magenta colors indicate costs, and the green trajectory shows the optimal path under the expected environment. Passive dynamics allow transitions to adjacent states with equal probability, including the option to remain in the same state. 
    \textbf{b.} Experiment 3: replanning after a change in target state. In the real environment, the previously expected target position P has high cost, whereas the zero-cost target is located at state H. After observing the unexpectedly high cost at P, the agent updates its cost estimates and recomputes the policy. The agent does not reach the new target because it is unknown, and prioritizes the known low-cost cell M.
    \textbf{c.} Experiment 4: replanning after changes in the passive dynamics. The cost estimates match the real environment, but some transitions are now blocked by obstacles. After encountering a blocked transition, the agent updates the passive dynamics matrix \(P\) and recomputes the policy without changing the cost representation. The agent follows a long path in the first episode. Once it updates its passive dynamics, the desire and executability are adapted simultaneously to lead the agent towards the new optimal path.
    }
    \label{fig:experiments34}
\end{figure}

Experiments 3 and 4 test a different form of flexibility. Here, the agent is a virtual mouse with complete knowledge of the pre-changed environment and will follow the expected optimal path. The environment is, nonetheless, different from its internal model (Fig~\ref{fig:experiments34}a). In Experiment 3, the zero-cost cell (the state where the mouse needs to go) is in a different location, requiring the agent to revise what is desirable and to readjust its long-run plan. In Experiment 4, a previously available transition becomes blocked by a wall, forcing the virtual mouse to revise what transitions are possible, that is, its short-term plan. Rather than learning a new control policy from scratch, the mouse updates either its cost or passive dynamics beliefs by observation, and uses them to recompute its desirability and priority.\\

In experiment 3, we test replanning when the target location differs from the agent's prior expectation. The virtual mouse initially expects the zero-cost state to be located at P, the bottom-right corner. In the true $4\times4$ grid, however, cell P has a high cost, whereas a new zero-cost target was located at cell H (Fig~\ref{fig:experiments34}b). This creates a mismatch between the mouse's cost expectation and the current environment, requiring the virtual mouse to update its desirability and to replan a new path.\\

During the first episode, the simulated mouse begins following the previously optimal route toward P. Eventually, the mouse encounters the unexpectedly high cost at P and it updates its cost beliefs. The new zero-cost state H, however, is still unknown, so the virtual mouse must wander until the new target cell is discovered. Nevertheless, the virtual mouse will never reveal the location of the new goal cell, because, according to its beliefs, it gives high priority to low-cost cells. Thus, in subsequent episodes, the mouse moves to cell M and remains there (Fig.~\ref{fig:experiments34}b).\\

In experiment 4, the virtual mouse is unaware that barriers block transitions between states I-M and states O-P, as shown in Fig.~\ref{fig:experiments34}c. When the mouse encounters a blocked transition, it updates the corresponding entries of the passive-dynamics matrix \(P\) and adapts both its short-term (executability) and long-term (desirability) plans. The difference with experiment 3 lies in that the virtual mouse does not change its cost beliefs; thus the goal itself has not changed. What changes is whether particular transitions can be executed. The desirability and executability are adjusted simultaneously by updating the passive dynamics to identify a feasible detour.\\

During the first episode, the virtual mouse attempts to follow the assumed optimal route. Eventually, the mouse encounters a barrier, updates its passive dynamics, and then detours to avoid the obstacle. As a result, trajectories are longer and more costly. In the next episodes, and with its updated passive dynamics, the mouse follows the new optimal path immediately.\\

Experiments 3 and 4 therefore illustrate two complementary forms of replanning. A change in costs requires the agent to reconsider where it should go, whereas a change in passive dynamics requires it to reconsider how it can get there. The same architecture accommodates both replanning and detouring by recomputing the corresponding affected values (cost or passive dynamics) with the information of the environment.

\section*{Discussion}

Animals are remarkably adaptable to new situations in part because they can transfer knowledge from one task to another. This flexible decision-making requires more than identifying the action with the lowest immediate cost. An adaptive agent must anticipate the long-term consequences of its choices, incorporate previous experience and environmental constraints, represent uncertainty, and ultimately convert these quantities into a concrete action. Here, we show that these functions can be implemented within a single neural architecture derived from linearly solvable Markov decision processes (LSMDP)\cite{ET:09, HK_VG_MO:12}. The architecture separates the decision process into four interpretable computations: executability represents which transitions are immediately possible and how prior tendencies bias them; cost-to-go constructs a long-term desirability landscape; priority combines these representations into an unnormalized quantity proportional to the optimal transition probabilities; and winner-take-all dynamics convert this distributed representation into a selected state transition. This decomposition provides a circuit-level account of how long-term planning and prior biases can jointly shape stochastic decisions without requiring each behavioral function to be implemented by an independent decision system.\\

A central aim of the model is to bridge the mathematical description of LSMDPs with mechanisms that can represent biological neural circuits\cite{PG_MR_RW:14, PP_ND:21}. The architecture relies on local synaptic interactions, avoids explicit divisive normalization and operates with non-negative variables that can be interpreted as firing rates. 
Our model applies Dale’s principle, in the sense that each neuron is either excitatory or inhibitory, but not both. 
Furthermore, the nonlinear operations required by the cost-to-go and WTA dynamics can be mapped onto sigma–pi units, an established model of nonlinear dendritic integration. Sigma–pi neurons are not themselves a contribution of this work; rather, our architecture provides a circuit-level use case in which their multiplicative dendritic computations arise naturally from the mathematical structure of the control problem. Long-term planning (from the cost-to-go subcircuit) and action selection (from the WTA) therefore provide two distinct population-level functionalities that can be implemented using a common cellular computational principle. In this sense, nonlinear dendritic integration provides a possible bridge between the abstract operations required by probabilistic control and the computations available to individual neurons.\\

The neural circuit formulated as a dynamic system also connects decision-making with time. In particular, the convergence rate of the WTA circuit depends on the separation between the priorities of competing alternatives. A clearly favored transition rapidly suppresses its competitors, whereas alternatives with similar priorities produce prolonged competition. Weak priorities similarly slow convergence, corresponding to situations in which none of the available alternatives is particularly favorable. The WTA settling time therefore provides a natural candidate for decision time and predicts longer deliberation both for ambiguous choices and for choices among poor alternatives, in agreement with previous studies\cite{JB_JT:93, MU_JM:01, BS_SS_JH_IK:22}. This relation is not imposed as an additional decision-difficulty mechanism but follows directly from the dynamics responsible for action selection. Moreover, because the WTA system follows a gradient-descent dynamics, this competition can also be interpreted as motion through an energy landscape whose geometry is determined by the current priorities. Noise and finite readout times further connect these dynamics to stochastic choice: decisions taken before full convergence are more susceptible to perturbations and therefore more likely to select lower-priority alternatives, whereas longer settling increasingly favors the highest-priority transition.\\

The navigation simulations illustrate how these circuit mechanisms can support different forms of adaptive behavior without changing the architecture itself. In the first two experiments, modifying only the expected costs of unobserved states shifts behavior between appealing to and avoiding novelty. Optimistic assumptions make unvisited states desirable and generate a qualitative analogue of neophilic behavior, whereas pessimistic assumptions reduce their desirability and produce a more conservative, neophobia-like strategy. 
Importantly, visiting unknown states is jointly determined by cost expectations and by the temporal dynamics of action selection. Early WTA readout introduces additional variability, which is beneficial when the agent's representation is incomplete or outdated but can be detrimental when the task requires following a well-known path. 
The replanning experiments reveal a complementary form of flexibility. When the costs of the environment change, the agent must revise its representation of which states are desirable; when the transition structure changes, it must revise which routes through the environment remain available. In both cases, new behavior can emerge by updating the affected environmental representation and recomputing the corresponding circuit dynamics rather than learning an entirely new policy from scratch. This separation may be important for understanding rapid adaptation: previous computations need not be discarded whenever the environment changes, but can instead be reused as the relevant cost or transition information is revised. The passive dynamics are particularly important in this respect. Mathematically, they specify the uncontrolled or reference transition probabilities; computationally, they encode both feasibility and pre-existing biases toward particular transitions; and, conceptually, they provide a possible link between accumulated experience and future decisions. An important extension will be to understand how such transition expectations are themselves learned, stored, and modified biologically rather than imposed directly on the circuit.\\

Several components of the architecture may also be useful beyond the specific decision problem considered here. The cost-to-go circuit implements the dominant eigenvector computation required by the linearly solvable control problem even when the underlying matrix is non-symmetric. Although we do not claim that the brain explicitly performs eigenvector calculations, the circuit provides a dynamical motif capable of extracting a dominant distributed representation from asymmetric recurrent interactions. Such a mechanism may be relevant to other neural computations requiring the extraction of global structure from locally interacting populations, such as signal processing, spatiotemporal decomposition\cite{MS:23}, and data and pattern recognition\cite{CS_JS:16, AC_RU:92}. The WTA circuit provides a complementary motif: it converts an unnormalized positive representation into action selection without first carrying out explicit divisive normalization\cite{GH_CK:97, WM_JB_PL_AP:06, DH_KZ:20}, %\cite{FSC_LFA_ADR:02, WM_JB_PL_AP:06, MC_DH:11, AP_JB_WM_PL:13}, 
while its gradient-descent formulation gives the computation an energy-minimization interpretation. These properties may make both subcircuits useful building blocks for other biologically inspired architectures.\\

The model nevertheless makes several simplifying assumptions. First, it operates over a discrete state space. Applying the same principles to real natural environments, like a mouse moving in a field rather than in a grid-world, therefore requires representing possible transitions as discrete states. For example, an animal could use landmarks to remember only specific discrete locations. Otherwise, the proposed architecture should be extended to cover LSMDPs on continuous-state problems. Second, the number of neuron units grows with the size of the state space, limiting scalability when every possible state is represented explicitly. Structured, hierarchical, or compressed state representations may therefore be necessary for larger problems. Third, the same passive-dynamics matrix appears as synaptic weights in more than one subcircuit. Whether biological circuits can establish and coordinate such matched representations is an open question. Mechanisms involving shared learning signals, memory systems, or interactions with non-neuronal cells such as astrocytes could provide hypotheses for such coordination, but this remains speculative and requires experimental support. The infinite-horizon formulation is another abstraction, because biological decisions are often made over context-dependent and finite temporal horizons.\\

A further limitation concerns learning itself. In the present simulations, observations directly update the estimated costs and passive dynamics, allowing us to isolate and study the planning and action-selection computations. Biological agents, however, must infer these quantities from noisy experience and modify their representations through learning. A natural next step is therefore to couple the architecture to biologically plausible mechanisms that update cost expectations and transition models through experience\cite{PP_ND:21, SB_GB_FB_SZ:25}. Another important direction is to test whether the functional roles proposed here correspond to identifiable neural populations or interactions across brain regions involved in planning, navigation, and action selection. Rather than assuming a one-to-one mapping between each mathematical subcircuit and a specific brain area\cite{MI_KD:11, XW:08, KD:08, MF:07}. This will require deriving experimentally testable signatures; for example, neural populations representing long-term desirability independently of current position, activity reflecting feasible transitions from the current state, or decision times that scale with differences between competing priority signals.\\

More broadly, the architecture suggests that flexible probabilistic decision-making does not necessarily require an explicit normalized action probability. We showed how long-term planning and previous bias can create a preference from which to directly select a stochastic action. All computations can emerge from interacting recurrent and feedforward neural dynamics, where nonlinear dendritic computations provide the required operations at the neuronal level. These principles may be useful in two complementary directions: as hypotheses about how biological circuits transform experience and future expectations into behavior, and as design principles for artificial agents that must reuse previous knowledge and rapidly adapt when their environment changes. Bridging these two perspectives may ultimately help identify which computational features of biological intelligence, rather than simply its behavioral outputs, are responsible for its characteristic flexibility.\\

\section*{Methods} 

\subsection*{Linearly solvable Markov decision processes}

In this paper, we adopt the formulation of linearly solvable Markov decision processes (LSMDPs)~\cite{ET:06, ET:09}. Rather than selecting discrete symbolic actions \(a\) that induce transition probabilities from state \(\bar{s}\), the agent directly specifies transition probabilities \(\pi(s\,|\,\bar{s})\). 
In Todorov's formulation, control corresponds to reshaping the passive dynamics \(p(s|\bar{s})\) at a cost measured by the Kullback–Leibler divergence \(D_\KL(\pi,p)\)~\cite{SK_RL:51, TC_JT:06}.
The instantaneous cost is defined as
\begin{equation}\label{eq:loss}
    \ell\left(\bar{s},\,\pi(\,\cdot\,|\,\bar{s})\right) := q(\bar{s}) + \DKL{\pi(\,\cdot\,|\bar{s})}{p(\,\cdot\,|\bar{s})}.
\end{equation}
where \(q(\bar{s})\) is the state-dependent cost in the current state $\bar{s}$ and the KL term penalizes deviations from the passive dynamics. The passive dynamics describe the uncontrolled evolution of the system, and may encode prior knowledge or baseline behavior.\\

Even though we considered a finite discrete state space $\mathcal{S}=\{s_1,\dots,s_N\}$, in an infinite time horizon problem, future trajectories grow exponentially with time. In consequence, optimal decisions cannot be obtained by greedy minimization of 
$\ell$. Instead, one defines the cost-to-go function \(v(s)\), representing the expected cumulative cost when starting from $s\in\mathcal{S}$ and acting optimally thereafter. Bellman’s optimality principle yields the average-cost equation
\begin{equation}\label{eq:BellmanNew}
    \rho + v(\bar{s}) = \min_{\pi(\,\cdot\,|\bar{s})}\left\{\ell\left(\bar{s},\pi(\,\cdot\,|\bar{s})\right) + \E_{\pi(\,\cdot\,|\bar{s})}[v(\,\cdot\,)]\right\}
\end{equation}
where \(\rho\geq0\) is the average loss in each state \cite{PG_MR_RW:14} and \(\E_\pi\) is the expected value function under the probability \(\pi\).\\

Now, the key property of KL-control arises when the nonlinear Bellman equation \eqref{eq:BellmanNew} becomes linear after the transformation \(z(s) := \exp(-v(s))\). The function $z$ is called \textit{desirability} because a smaller cost-to-go $v(s)$ implies a greater desire $z(s)$ to go to state $s$. Substituting into equations \eqref{eq:loss} and \eqref{eq:BellmanNew}, yields the multiplicative Poisson equation (MPE)~\cite{PG_MR_RW:14}:
\begin{equation}\label{eq:Z=(EP)Z}
    \lambda \vect{z} = (EP)\vect{z}
\end{equation}
where the eigenvector \(\vect{z} = (z(s_1),\dots,z(s_N))^\top\) (also denoted as \((z_1,\dots,z_N)^\top\)) encodes the desirability of every state, \(E\) is a diagonal matrix with entries \(\exp(-q(s)) \ \ \forall s\in\mathcal{S}\); \(P\) is the row-stochastic matrix of the passive dynamics and \(\lambda=e^{-\rho}\). This eigenvector formulation is particularly attractive from a neural perspective, as it transforms optimal control into a fixed-point problem that can, in principle, be solved through distributed recurrent dynamics that we will describe in the next subsection.

In addition, the optimal policy admits a closed-form expression:
\begin{equation}\label{eqn:optimal_KL_policy}
    \pi(s_i|\bar{s}) = \frac{p(s_i|\bar{s})\exp\left(-v(s_i)\right)}{\sum\limits_{s_j\in\mathcal{S}}p(s_j|\bar{s})\exp\left(-v(s_j)\right)} = \frac{p(s_i|\bar{s})\,z_i}{\sum\limits_{s_j\in\mathcal{S}}p(s_j|\bar{s})\,z_j},
\end{equation}
which is a softmax distribution over successor states (the same as Eq.~\eqref{eq: op policy  softmax}). The policy is optimal in the sense that the agent samples transitions proportionally to their desirability while remaining close to the passive dynamics.\\

In the next subsection, we construct recurrent neural circuits whose fixed points solve the MPE~\eqref{eq:Z=(EP)Z} and approximate the optimal policy~\eqref{eqn:optimal_KL_policy}. We analyze their convergence, existence and uniqueness properties under standard assumptions.

\subsection*{Neural implementation and convergence analysis}

Here, we analyze the mathematical properties of the dynamic system \eqref{eq: executability}-\eqref{eq:WTA}. In the system, the cost-to-go subcircuit converges to the principal eigenvector of Eq.~\eqref{eq:Z=(EP)Z}, while the remaining subcircuits combine this solution with the passive dynamics to approximate the policy of Eq.~\eqref{eqn:optimal_KL_policy}. Each subcircuit defines a locally Lipschitz dynamical system and therefore admits a unique solution for any given initial condition. We describe next how each equation's solution has a unique asymptotically stable equilibrium point in the positive orthant \(\R^N_{\geq0}:=\{(x_1,\dots,x_N)\in\R^N:x_i\geq0\ \ \forall i\in\{1,\dots,N\}\}\), representing the optimal neuronal configuration of the circuit; but we refer to the Supplementary Information for the detailed calculations.

In addition, each component of the cost-to-go, executability, priority, and WTA subcircuits can be consistently interpreted as a neuronal firing rate because, by Nagumo’s Theorem\cite{MN:42}, the positive orthant \(\R^N_{\geq0}\) is forward invariant under the dynamical system of equations~\eqref{eq: executability}-\eqref{eq:WTA}. Therefore, for non-negative initial conditions, all variables \(\vect{z,e,x,y}\in\R^N_{\geq0}\) remain non-negative for all future times and guarantee biological interpretability. All convergence results reported are therefore understood within $\R^N_{\geq0}$.\\

First, we describe the executability subcircuit's convergence properties. The system \eqref{eq: executability} can be written in vector form using \(\vect{e}:=(e_1,\dots,e_N)\) as 
\begin{equation}\label{eq:executability vector}
    \dot{\vect{e}}=-\vect{e} + P^\top\vect{s}
\end{equation}
where \(\vect{s}\) is a one-hot vector indicating the current state. 
Note that Eq.~\eqref{eq:executability vector} (and Eq.~\eqref{eq: executability}) is a decoupled system. This means that the circuit is a feed-forward network where the executability neurons do not share information among them. The system evolves according to the solution \(\vect{e}(t) = \vect{e}(t_0)e^{-t} + (1-e^{-t})P^\top\vect{s}\), showing an exponentially fast convergence towards \(P^\top\vect{s}\) (the row of $P$ corresponding to the current state). In other words, the equilibrium point is the probability vector of transitioning from the current state to any other, by the passive dynamics. Despite its simplicity, the Executability circuit encodes the relevant environment's information in each position.\\

Next, we describe the convergence properties of the cost-to-go circuit. Denoting \(\vect{z}:=(z_1,\dots,z_N)^\top\), the system~\eqref{eq:Cost-to-go_Net} can be expressed in a single N-dimensional equation as 
\begin{equation}\label{eq:cost-to-go vector}
    \dot{\vect{z}} = (EP)\vect{z} - \mu(\|\vect{z}\|^2-1)\vect{z} \hspace{1cm} \mu>0
\end{equation}
with \(\|\cdot\|\) being the Euclidean norm.
Equation~\eqref{eq:CostNN_a} comes from expressing \eqref{eq:cost-to-go vector} in its components and substituting the squared Euclidean norm by a new variable $z_0$. 
Introducing $z_0$ responds to reducing non-linearities and resembling classic multiplicative models~\cite{MC_SG:83, SG:13}, providing a more biologically grounded interpretation.
In Eq.~\eqref{eq:CostNN_b}, $z_0$ converges exponentially fast to the squared Euclidean norm of vector $\vect{z}$ with rate $\tau_z$, and models the faster activity of an inhibitory interneuron. 
The fixed points of \eqref{eq:cost-to-go vector} correspond to eigenvectors $v_i$ of $EP$ with eigenvalues $\lambda_i$ and norm \(\sqrt{1+\lambda_i/\mu}\). 
We assumed the matrix \(P\) to be irreducible, as in other LSMDP problems\cite{PG_MR_RW:14}, which means that any state of the graph induced by the passive dynamics can be reached from any other state in a finite number of transitions. This assumption guarantees, by the Perron-Frobenius theorem, that \(EP\) possesses a unique positive eigenvector associated with a dominant eigenvalue \(\lambda>0\). We proved (see Sup. Inf.) that the dominant eigenvector is the unique attracting direction and, by the comparison lemma, that the norm of the solution $\vect{z}(t)$ converges to \(r:=\sqrt{1+\lambda/\mu}\). This ensures that, within \(\R_{\geq0}^N\), there is only one asymptotically stable equilibrium point.\\

On the one hand, each component converges to the direction of the leading eigenvector at an exponential rate determined by its spectral gap with the dominant eigenvalue. On the other hand, the norm converges exponentially fast with rate $\mu\,r$. In consequence, solutions converge exponentially fast with a rate 
\begin{equation*}\label{eq:conv_rate_CtG_Methods}
    \min\left\{\mu\,r^2, \ \min\{\lambda-\operatorname{Re}(\gamma)\ |\ \gamma\mbox{ is an eigenvalue of }EP\}\right\}.
\end{equation*}
The parameter $\mu$ controls the norm of the principal eigenvector and, in consequence, the overall firing rates of the neurons at equilibrium.\\

Note that the desirability vector does not depend on the current position, but on the cost and the passive dynamics, which are respectively encoded in the $E$ and $P$ matrices. The agent moving to a different position does not affect the desire for any position as long as neither $E$ nor $P$ changes. In other words, the agent does not change its desirability unless it changes its internal model of the environment ($E$ and $P$).\\

The mathematical analysis of the priority subcircuit is analogous to the executability one. In vector form, and using \(\vect{x}:=(x_1,\dots,x_N)\), equation~\eqref{eq:priority} reads
\begin{equation}\label{eq:priority vector}
    \dot{\vect{x}}=-\vect{x}+\vect{e}\odot\vect{z}
\end{equation}
with $\odot$ the element-wise product.
Equation \eqref{eq:priority vector} is also a decoupled system, representing a feed-forward network. The system evolves according to the solution \(\vect{x}(t) = \vect{x}(t_0)e^{-t} + (1-e^{-t})\vect{z}\odot\vect{e}\), which converges exponentially fast to the product of $\vect{z}$ and $\vect{e}$. In other words, the priority circuit integrates the solution of the MPE (Eq.~\eqref{eq:Z=(EP)Z}) obtained from the cost-to-go subcircuit, with the output of the executability subcircuit, to compute the numerator of the optimal policy (Eq.~\eqref{eqn:optimal_KL_policy}).\\

The last subcircuit to analyze is the winner-take-all (WTA) of Eq.~\eqref{eq:WTA}, whose input is the priority $\vect{x}$ and whose output is an action (a new state to which to transition). Since the priority vector does not represent the optimal policy distribution \eqref{eqn:optimal_KL_policy} but only its numerator, the WTA circuit we propose does not sample a random action from $\vect{x}$ nor \eqref{eqn:optimal_KL_policy}. To explain the behavior of the WTA circuit, let us write the dynamical system in vector notation with $\vect{y}:=(y_1,\dots,y_N)$ as
\begin{equation}\label{eq:WTA vector}
    \dot{\vect{y}}=\vect{y}\odot(\alpha\vect{x}-\|\vect{y}\|^2) \hspace{1cm} \alpha>0.
\end{equation}
Similar to the cost-to-go subcircuit, we used a new variable $y_0\in\R$, in Eq.~\eqref{eq:WTA_b}, to compute the squared Euclidean norm of $\vect{y}$. The variable $y_0$ represents the activity of an interneuron, which converges faster than the other neurons because we assume $\tau_y<1$. Explicitly, $y_0$ converges exponentially fast following \(y_0(t) = y_0(t_0)e^{-\tau_y\,t} + (1-e^{-\tau_y\,t})\|\vect{y}\|^2\).
Importantly, the WTA dynamics~\eqref{eq:WTA} can also be written as \(\dot{\vect{y}}=-\nabla E_\vect{x}(\vect{y})\) with
\begin{equation}
E(\vect{y}):= -\frac{\alpha}{2}\|\vect{y}\|^2_X+\frac{1}{4}\|\vect{y}\|^4,
\end{equation}
and \(\|\vect{y}\|_X^2 := \sum_{i=1}^Ny_i^2x_i\). Thus, the system is a gradient descent flow of the energy function $E$ converging to a local minimum from almost all initial conditions in the positive orthant.

The explicit solution of Eq.~\eqref{eq:WTA vector} is 
\begin{equation} \label{eq: wta solution}
    y_i(t) = \frac{y_i(0)e^{\alpha x_i\,t}}{\sqrt{1+ \sum_{j=1}^Ny^2_j(0)b_j(t)}} \hspace{.7cm}\mbox{ where }\ b_j(t) := \frac{e^{2\alpha x_j\,t}-1}{\alpha x_j} 
\end{equation}
whose proof can be found in Proposition~9 of the Supplementary Information. From the explicit solution, we can deduce the WTA circuit converges exponentially fast with rate \(\min\{\alpha|x_i-x_j|:\ x_i\neq x_j\mbox{ for }\ i,j\in\{1,\dots,N\}\}\).

For generic inputs with a unique maximal component \(x_i\), the unique attractor equilibrium point in \(\R^N_{\geq0}\) is
\begin{equation}\label{eq: wta eq point}
    (0,\dots,0,\sqrt{\alpha\,x_i}, 0,\dots,0)
\end{equation}
(see Sup. Inf.) and represents the action of moving to position $i$. Therefore, in the deterministic case, the agent will always move to the state that has the highest priority, i.e., the highest probability. 
To allow selection of alternative actions, we add a diffusion term to the dynamics. Specifically, we incorporate additive noise of amplitude \(\sigma>0\) driven by a Brownian motion $W_t$ into Eqs.~\eqref{eq:executability vector}-\eqref{eq:WTA vector}, yielding the stochastic differential equation (SDE)
\begin{equation}\label{eq:vector stoc}
    \dd U_t = a(U_t)\dd t +  \sigma\, \dd W_t
\end{equation}
where \(a\) denotes the deterministic drift defined by Eqs.~\eqref{eq:executability vector}-\eqref{eq:WTA vector}, and \(U_t\) represents the joint of the executability, desirability, priority and WTA variables.\\

Figure~\ref{fig:energyMaps}e plots the mean Euclidean distance between the WTA neurons of Eq.~\eqref{eq: wta solution} and the equilibrium point, after 1000 repetitions. The initial conditions were chosen at random between 0 and 20 and the parameter $\alpha$ was set to 1. Each line represents the WTA dynamics with different priority values $(x_1,x_2)\in\{(1,4),(78,81),(1,20),(1,81)\}$. 
The heatmap in Fig.~\ref{fig:PrioWTAAction}c was obtained by computing the Euclidean distance between the optimal softmax policy and the policy generated by the WTA circuit. For each condition, the WTA policy was estimated by simulating the circuit 100 times, selecting the most active WTA neuron at the specified readout time in each simulation, and normalizing the resulting selection counts to obtain an empirical probability distribution. 
The stochastic differential equations~\eqref{eq:vector stoc} were integrated using the Euler--Maruyama method with the specified noise amplitude and parameters \(\tau_z=\tau_y=1\), \(\mu=2\), and \(\alpha=50\). The integration time step was varied according to
\[
\Delta t =
\begin{cases}
0.02, & 0\leq t\leq50,\\
0.1, & 50 < t < 7.5\cdot10^5,\\
0.2, & t\geq 7.5\cdot10^5.
\end{cases}
\]

\subsection*{Experiments' details}

Each experiment consisted of six episodes. At the beginning of each episode, the agent was initialized in the upper-left corner of the \(4\times4\) grid, corresponding to state A. An episode terminated when the agent reached the unique zero-cost target state. To avoid episodes in which the agent failed to reach the target, episodes were also terminated if the agent repeated the same state consecutively.\\

The agent has a 16-dimensional vector representing the cost in each state and a $16\times16$ matrix with the passive dynamics. Each row $i$ of the passive dynamics matrix indicates the probability of transition from that state $i$ to any other state. The passive dynamics assigns equal probability to move to any of the adjacent cells, and zero probability to any other cell. This vector and matrix are the internal representation the agent has of the environment, but they may not reflect the true values. Nevertheless, the agent updates its internal representation by direct observation of the cost of the adjacent cells after every transition. If it encounters a wall, the agent adapts the corresponding row of the passive dynamics matrix, assigning a zero value to the blocked state transition, and setting equal probability to the remaining adjacent cells.\\

At every state, or cell on the grid, the agent calculates the desirability using equation~\eqref{eq:Z=(EP)Z} and the priority using the numerator of \eqref{eqn:optimal_KL_policy} (using its internal values of cost and passive dynamics) and selects the state with the largest priority as the next transition. 
Basically, the agent acts following greedy selection on the optimal policy, which is equivalent to running the dynamics of its neural circuit (Eqs.~\eqref{eq: executability}-\eqref{eq:WTA}) until full convergence.\\

\section*{Data availability}
All data required to evaluate the conclusions of this study and reproduce the reported experiments are provided in the paper, the Supplementary Information, and the accompanying code repository. Our work does not utilize any specific dataset.

\section*{Code availability}
The source code for all figures in the main text and in the Supplementary Information is provided as a Source Data file at \url{https://gitlab.com/rublaguado/neural_circuit_for_klcontrol}. The file also contains the code to replicate the described experiments.

\bibliography{ExtendBib}

\section*{Acknowledgements}
We acknowledge the use of ChatGPT–5.6 for assistance with improving the wording and grammar of this document. All outputs were carefully reviewed and verified by the authors. No AI tools were used to produce scientific findings or perform analysis.

\section*{Authors contributions}
FB and GR designed the project and conceived the theoretical framework. RBA developed the mathematical analysis and simulations with inputs from FB and GR. RBA wrote the manuscript with feedback from FB and GR. All authors reviewed the manuscript.

\section*{Competing interest}
The authors declare no competing interests.

\section*{Additional information}
\textbf{Supplementary Information} accompanies this paper.

\end{document}

% ==================== Title page ====================
\begin{titlepage}
  \centering
  \vspace*{20mm}
  {\Huge\bfseries Supplementary Information\par}
  \vspace{15mm}
  {\LARGE\bfseries \papertitle\par}
  \vspace{15mm}
  {\large \paperauthors\par}
  \vspace{5mm}
  {\normalsize \paperaffiliations\par} % Delete if not needed
  %\vspace{12mm}
  %{\large \paperdate\par}
  \vfill
\end{titlepage}

% Main document starts on a new page, numbered 1.
\pagenumbering{arabic}
\appendix % Sections will be indexed with letters

% ==================== Figures ====================
\section{Supplementary Figures}

\begin{figure}[H]
    \centering
    \includegraphics[width=0.95\linewidth]{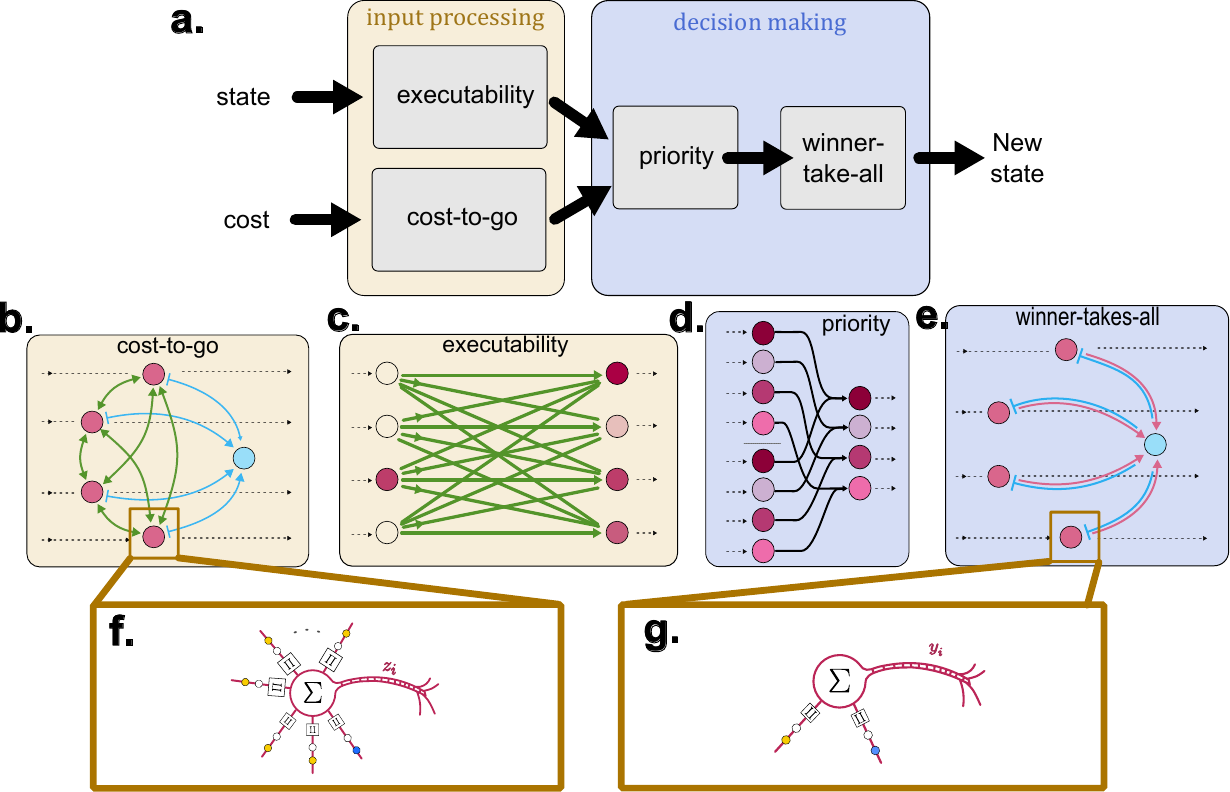}
    \caption{\textbf{General scheme of the proposed circuit and components.}
    \textbf{a.} The circuit is made by four subcircuits. The executability and the cost-to-go collect the cost and the state inputs, and respectively compute the short- and long-term plans (or desirability). The priority subcircuit combines the output of the executability and the cost-to-go to create a preference for each state. The winner-take-all (WTA) subcircuit selects the state with the largest priority (unless noise is added or decision is made before convergence). Here, we consider a 4-state environment. 
    \textbf{b.} The cost-to-go subcircuit is a recurrent circuit, with 4 neurons connected all-to-all and a global inhibitory interneuron (blue). 
    \textbf{c.} The executability subcircuit is feedforward and receives a one-hot vector representing the current state. In the cost-to-go and the executability, the green synapses are weighted by the passive dynamics matrix. 
    \textbf{d.} The priority subcircuit merges the output of the cost-to-go and the executability in a feedforward manner. It combines the long-term and short-term plans to create a preference for each state. 
    \textbf{e.} In the WTA subcircuit, the neurons interact recursively by the mediation of an inhibitory interneuron (blue). Only the neuron with the strongest inputs will remain active. 
    \textbf{f.} A cost-to-go neuron \(z_i\) is represented by a sigma-pi unit with (at least) 5 dendrites, each receiving information from the other cost-to-go neurons. 
    \textbf{g.} A WTA neuron \(y_i\) is modeled by a sigma-pi unit that receives inputs in only two dendrites, independently of the number of neurons in the subcircuit.
    }
    \label{fig:SupInf_scheme}
\end{figure}

\clearpage

% ==================== Main text ====================
\section{Supplementary methods}

In this section, we present the mathematical analysis for the cost-to-go and the winner-take-all (WTA) subcircuits. We will prove that each dynamic system has a unique equilibrium point in the positive orthant that is an attractor, and that there exists global convergence to it under mild assumptions.

We define the positive orthant as \(\R^N_{\geq0}:=\{(x_1,\dots,x_N)\in\R^N |\, x_i\geq0\ \ \forall i\in\{1,\dots,N\}\}\), and \(\R^N_{>0}\) and \(\R^{N\times N}_{\geq0}\) likewise. We focus our study on the positive orthant because we interpret each vector component as a firing rate of a neuron. We also assume \(N\geq2\) because it corresponds to a state space with at least 2 states (or positions). We will denote the Euclidean norm in \(\R^N\) by \(\|\cdot\|\).

We assume the state space \(\mathcal{S}\) is a discrete set of states or positions, which can be understood as a graph. For the agent to be able to move from one state to another, we assume \(\mathcal{S}\) is a connected graph. This is equivalent to asking that its adjacency matrix be irreducible.

\begin{Definition*}
    We say that a matrix \(A\in\R^{N\times N}\) (\(N\geq2\)) with non-negative entries is irreducible if
    \[\sum_{k=0}^{N-1}A^k>0.\]
\end{Definition*}

In our case, the adjacency matrix of the graph that describes the state space is the Passive Dynamics matrix, which marks the graph edges as probabilities. 
The main result from irreducible matrices is the Perron-Frobenius theorem:

\begin{Theorem*}[Perron-Frobenius]\label{Perron-Frobenious}
    Let \(A\in\R^{N\times N}\) (\(N\geq2\)) have non-negative entries and be irreducible. Then 
    \begin{itemize}
        \item there exists a real eigenvalue \(\lambda>0\) which is simple, and such that \(\lambda>|\gamma|\) for every other eigenvalue \(\gamma\); and
        \item there exists a eigenvector of \(\lambda\) in \(\R^N_{>0}\) (unique up to scalar multiplication).
    \end{itemize}
\end{Theorem*}
We call this eigenvalue the \textit{leading eigenvalue} and this eigenvector the \textit{leading eigenvector} of \(A\) respectively. The Perron-Frobenius theorem also says that the leading eigenvector of an irreducible matrix is the only eigenvector with all positive components.

Note that the leading eigenvector of an irreducible matrix can have all negative entries. We are interested only in the study of the positive orthant, therefore we will always refer to the eigenvector in \(\R^N_{>0}\) when mentioning the leading eigenvector of an irreducible matrix.

\subsection*{Properties of the cost-to-go subcircuit}\label{Appendix A}

The cost-to-go subcircuit (Eq.~(3) in the main text) solves the multiplicative Poisson equation $\lambda z=Az$ (Eq.~10) by converging to the leading eigenvector of a given irreducible matrix \(A\). 
We want to show that the dynamic system of the cost-to-go subcircuit has a unique attractor equilibrium point in the positive orthant, and that it corresponds to the leading eigenvector of \(A\).
Remember we can write the cost-to-go circuit in vector notation as 
\[\dot{z}=Az-(\mu\|z\|^2-\alpha)z \hspace{.7cm} \alpha>0,\ \mu>0,\ z\in\R^N\]

If \(A\in\R^{N\times N}_{\geq0}\), Nagumo's theorem ensures the positive orthant is forward invariant in time.

\begin{Proposition}
    If \(A\in\R_{\geq0}^{N\times N}\) is a non-negative matrix and we define the vector field \(f:\R^N\rightarrow\R^N\) as \(f(z)=Az - (\mu\|z\|^2-\alpha)z\) for some \(\mu,\alpha>0\), then the positive orthant \(\R^N_{\geq0}\) is forward invariant for \(f\)
\end{Proposition}
\begin{proof}
    Applying Nagumo’s Theorem, the positive orthant is forward invariant for a vector field \(f\) if and only if \(f(z)\in\R^N_{\geq0}\ \ \forall z\in\partial\R^N_{\geq0}\). Let denote by \(f^i(z)\) the \(i\)-th component of \(f(z)\). Now we take a point \(z\) on the boundary of \(\R^N_{\geq0}\), i.e. a point with at least one component equal to zero; let's say \(z_i=0\). We can see that
    \[ f^i(z) = \sum_{k=1}^N a_{ik}z_k - (\mu\|z\|^2-\alpha)z_i = \sum_{k=1}^N a_{ik}z_k \geq 0. \]
\end{proof}

We now study the equilibrium points of the system.

\begin{Proposition}\label{A-prop:eq_points}
    Given \(\mu>0\), \(\alpha>0\) \(A\in\R^{N\times N}\) and \(z(t):\R\rightarrow\R^N\) differentiable, the non-zero equilibrium points of \(\dot{z} = Az - (\mu\|z\|^2 -\alpha)z\) are the eigenvectors \(v\in\R^N\) of \(A\) with eigenvalue \(\lambda>-\alpha\) and norm \(\|v\| = \sqrt{\frac{\lambda+\alpha}{\mu}}\)
\end{Proposition}
\begin{proof}
    \[
    \dot{z}=0 \ \Leftrightarrow\ \ Az = (\mu\|z\|^2-\alpha)z\ \Leftrightarrow
    \]\[
    \Leftrightarrow\ \ z \mbox{ is an eigenvector of A with eigenvalue } \mu\|z\|^2 -\alpha
    \]
    If we denote with \(\lambda\) the eigenvalue of \(z\), that is \(\lambda=\mu\|z\|^2 -\alpha\), we can solve the norm as
    \begin{equation}\label{eq: norm eq point}
    \|z\| = +\sqrt{\frac{\lambda+\alpha}{\mu}}
    \end{equation}
    which is a real value only if \(\lambda>-\alpha\).
\end{proof}

Note that if the matrix is irreducible, by the Perron-Frobenius theorem, there is only one eigenvector in the positive orthant, thus only one equilibrium point apart from the origin. We will prove (proposition~\ref{prop:GlobalEstability}) that the leading eigenvector is the only global attractor in the positive orthant. First, we prove that when the matrix is irreducible, the direction of the leading eigenvector is an attractive subspace.

\begin{Lemma}\label{lem: conv to lead eigen}
    If \(A\in\R^{N\times N}_{\geq0}\) is irreducible, then any solution \(z(t)\) of the system \(\dot{z} = Az-(\mu\|z\|^2-\alpha)z\) with \(\mu,\alpha>0\) and with initial condition \(z_0\in\R^N_{\geq0}\smallsetminus\{\vectorzeros\}\), converges to the subspace generated by the leading eigenvector of $A$ exponentially fast with rate
    \[ \min\{\lambda-\operatorname{Re}(\gamma_i)\ |\ \gamma_i \mbox{ is an eigenvalue of }A\} \]
\end{Lemma}
\begin{proof}
    Let \(\{v_1,\dots,v_N\}\) be a set of linearly independent generalized eigenvectors of \(A\), and let \(v_N\in\R^N_{>0}\) be the leading eigenvector. Any solution \(z(t)\) can be expressed as
    \[ z(t) = \sum_{i=1}^N b_i(t)v_i \]
    for some \(b_i(t)\in\R\) differentiable. We will prove that \(b_i\rightarrow 0\) for all \(i\neq N\) when \(t\) tends to infinity.\\

    \hangindent=1cm\hangafter=0
    If \(z\) is a solution of the system, it must satisfy
    \[
    \begin{array}{rl}
        \dot{z}(t) & = \sum_{i=1}^N \dot{b}_i(t)v_i \\
        \dot{z}(t) & = A\left(\sum_ib_iv_i\right) - (\mu\|z\|^2-\alpha)\left(\sum_ib_iv_i\right) \\
         & = \sum_ib_i\left[Av_i - (\mu\|x\|^2-\alpha)v_i\right]
    \end{array}
    \]
    \begin{equation}\label{aux: 2}
        \Rightarrow\ \ \ \ \sum_{i=1}^N \dot{b}_i(t)v_i = \sum_{i=1}^Nb_i\left[Av_i - (\mu\|z\|^2-\alpha)v_i\right]
    \end{equation}
    Without loss of generality, we focus on a set of generalized eigenvectors \(\{v_1,\dots,v_m\}\) with \(m<N\) associated with the same eigenvalue \(\gamma\). This means
    \[  %\left\{ 
    \begin{array}{clc}
        Av_1 & = \gamma v_1, & \\
        Av_{k} & = \gamma v_{k} + v_{k-1} & \forall k\in\{2,\dots,m\}.
    \end{array} %\right.
    \]
    Substituting in equation~\eqref{aux: 2} we obtain
    \[
    \sum_{i=1}^m \dot{b}_i(t)v_i\ =\ b_1[\gamma v_1 - (\mu\|z\|^2-\alpha)v_1] + \sum_{i=2}^m b_i\left[\gamma v_i + v_{i-1} - (\mu\|x\|^2 -\alpha)v_i\right]
    \]
    Since the vectors \(v_i\) are linearly independent, we can group the above expression by vectors into \(m\) different equations:
    \[ \left\{\begin{array}{rl}
    \dot{b}_iv_i = & b_i\gamma v_i + b_{i+1}v_i - (\mu\|z\|^2-\alpha)b_iv_i \hspace{0.7cm} \forall i\in\{1,\dots,m-1\} \\
    \dot{b}_mv_m = & b_m\gamma v_m - (\mu\|z\|^2-\alpha)b_mv_m.
    \end{array} \right.  \]
    The norm of \(z\) does not depend on the vectors \(v_i\), and they are linearly independent, therefore we can obtain equations (almost decoupled) in the parameters \(b_i(t)\)
    \begin{subequations}
    \begin{empheq}[left=\Rightarrow\empheqlbrace]{align}
         \dot{b}_i = & \ b_i\gamma + b_{i+1} - (\mu\|z\|^2-\alpha)b_i \hspace{0.7cm} \forall i\in\{1,\dots,m-1\} \label{eq:bi1} \\
         \dot{b}_m = & \ b_m\gamma - (\mu\|z\|^2-\alpha)b_m. \label{eq:bi2}
    \end{empheq}
    \end{subequations}
    We can reason the same way to obtain an equation for \(b_N\), which, since the leading eigenvector is simple (A is irreducible), we obtain
    \begin{equation}\label{eq:bN}
        \dot{b}_N = \ b_N\lambda - (\mu\|z\|^2-\alpha)b_N.
    \end{equation}
    Note that \(b_N\) is bounded because \(\R_{\geq0}^N\) is forward invariant and because \(\dot{b}_N<0\) for large \(\|x\|\).
    
    To prove every \(b_i\) different from \(b_N\) tends to zero, we define the projective coordinates
    \[\theta_i(t)=\frac{b_i(t)}{b_N(t)}\ \ \ \forall i\in\{1,\dots,m\}\]
    where \(b_N(t)>0\) for all \(t\in\R\) by lemma~\ref{lem: b1 no zero}.
    We want to prove that \(\theta_i(t)\) tends to zero. Deriving we obtain
    \begin{equation}\label{eq:dot Theta}
    \dot{\theta_i}=\frac{\dot{b}_ib_N - b_i\dot{b}_N}{b_N^2} \ \ \ \forall i\in\{1,\dots,m\}.
    \end{equation}
    Substituting \eqref{eq:bi2} and \eqref{eq:bN} we solve
    \[
    \begin{array}{rl}
        \dot{\theta}_m= & \frac{1}{b_N^2}(\gamma b_mb_N - (\mu\|z\|^2-\alpha)b_mb_N - \lambda b_mb_N + (\mu\|z\|^2-\alpha)b_mb_N) \\
        = & \frac{b_m}{b_N}(\gamma-\lambda) = \\
        = & \theta_m(\gamma-\lambda),
    \end{array}
    \]
    whose solution is \(\theta_m=C_me^{(\gamma-\lambda)t}\) for some constant \(C_m\). Since \(\lambda>|\gamma|\) for any other eigenvalue (\(A\) irreducible), then \(\theta_m\xrightarrow{t\rightarrow\infty}0\) exponentially fast with rate $\lambda-\operatorname{Re}(\gamma)$. In consequence, since \(b_N\) is bounded,
    \[\lim_{t\rightarrow\infty}b_m = \lim_{t\rightarrow\infty}\theta_m(t)b_N(t) =  0 . \]
    To solve the other components \(b_i\) (with \(i\in\{1,\dots,m-1\}\)) we substitute \eqref{eq:bi1} and \eqref{eq:bN} in \eqref{eq:dot Theta} as follows
    \[
    \begin{array}{rl}
        \dot{\theta}_i= & \frac{1}{b_N^2}(\gamma b_ib_N + b_{i+1}b_N - (\mu\|z\|^2-\alpha)b_ib_N - \lambda b_ib_N + (\mu\|z\|^2-\alpha)b_ib_N) \\
        = & \frac{1}{b_N}\left[(\gamma-\lambda)b_i + b_{i+1}\right] = \\
        = & \theta_i(\gamma-\lambda) + \theta_{i+1} \hspace{2cm} i\in\{1,\dots,m-1\}
    \end{array}
    \]
    Knowing the solution for \(\theta_m\) we can solve by induction from \(\theta_{m-1}\) to \(\theta_1\) (see lemma~\ref{lem: theta}) and obtain that 
    \[
    \theta_{m-k}(t) =  \left(\frac{t^{k}}{k!}C_m + \frac{t^{k-1}}{(k-1)!}\,C_{m-1} + \dots + C_{m-k} \right)\, e^{(\gamma-\lambda)t}\ \ \ \ \forall k\in\{1,\dots,m-1\}
    \]
    (with \(C_m,\dots,C_1\in\R\)) which also tends to zero exponentially fast with rate $\lambda-\operatorname{Re}(\gamma)$. Thus
    \[\lim_{t\rightarrow\infty}b_{m-k} = \lim_{t\rightarrow\infty}\theta_{m-k}(t)b_N(t) =  0 \ \hspace{1cm} \forall k\in\{1,\dots,m-1\}\]
    completing the proof.
\end{proof}

Now we can prove that every trajectory will converge, not only to the direction of the leading eigenvector, but to its equilibrium point: the leading eigenvector with norm \(\sqrt{(\lambda+\alpha)/\mu}\).

\begin{Proposition}\label{prop:GlobalEstability}
    Assume the matrix $A\in\R^{N\times N}$ is irreducible and has a strictly dominant eigenvalue $\lambda>0$ with norm-one dominant eigenvector $v_1\in\R^N_{>0}$. Let \(r:=\sqrt{(\lambda+\alpha)/\mu}\) for some $\alpha,\mu>0$. Then, 
    for each initial conditions \(x(0)\in\R^N_{\geq0}\smallsetminus\{\vectorzeros\}\), the trajectory $z(t)$ of the dynamics \(\dot{z}=Az-(\mu\|z\|^2-\alpha)z\)  converges to $r\,v_1$ exponentially fast with rate
    \[ 
    \min\left\{\mu\,r^2, \ \min\{\lambda-\operatorname{Re}(\gamma_i)\ |\ \gamma_i\mbox{ is an eigenvalue of }A\}\right\}
    \]
\end{Proposition}
\begin{proof}
    By the Perron-Frobenius theorem and proposition~\ref{A-prop:eq_points}, we know that the unique non-zero equilibrium point in the positive orthant is the leading eigenvector $v_1$ with norm $r$.
    We also know from lemma~\ref{lem: conv to lead eigen} that any solution of the system converges to the span of $v_1$ exponentially fast with rate $\min\{\lambda-\operatorname{Re}(\gamma_i)\ |\ \gamma_i\mbox{ is an eigenvalue of }A\}$. To finish the proof, we need to prove that the component along the eigenvector $v_1$ converges to $r$.\\
    If we take an orthonormal base $\{v_1,\dots,v_N\}$ in $\R^N$ (where $v_1$ is the leading eigenvector) we can write any trajectory $x(t)$ as
    \[x(t):=\sum_{i=1}^Nc_i(t)v_i\]
    We want to prove that $c_1(t)$ converges to $r$ as $t$ goes to infinity. 
    As in lemma~\ref{lem: conv to lead eigen}, we can see that $c_1$ evolves according to
    \begin{equation}
    \dot{c}_1=\ \ \lambda c_1 - (\mu\|z\|^2-\alpha)c_1 \leq\ \ \ \lambda c_1 - (\mu\,c_1^2 - \alpha)c_1 \ =\ (\lambda+\alpha)c_1 - \mu\,c_1^3
    \end{equation}
    where the inequality comes from \(\|x\|^2=\sum_{i=1}^N c_i^2\).
    
    The function \(\bar{f}(t,y)=(\lambda+\alpha) y-\mu\,y^3\) \ \ is locally Lipschitz in $y$ and the solution of the system $\dot{y}=f(t,y)$ is $\bar{y}(t)=\sqrt{\frac{r^2\exp\{2\mu r^2t\}}{\bar{K} + \exp\{2\mu r^2t\}}}$, where $\bar{K}\in\R$ depends on the initial condition. By the Comparison Lemma%~\cite{HK:22} 
     we deduce that
    $ b_1\leq \bar{y}$.\\

    On the other hand, we define $d(t)^2:=\sum_{i=2}^Nc_i(t)^2$; which is continuous and goes to zero as $t$ goes to infinity because lemma~\ref{lem: conv to lead eigen}. In consequence, for every $\varepsilon>0$ there is a time $T>0$ such that $d(t)<\varepsilon\ \ \ \forall t>T$. Thus:
    \begin{equation}
    \dot{c}_1 = \lambda c_1- \left[\mu\left(\,c_1^2+d(t)^2\right) - \alpha\right]c_1 \ \ >\ \ \lambda c_1 -\left[\mu\left(c_1^2+\varepsilon^2\right) -\alpha\right]c_1\ =\ (\lambda+\alpha-\mu\varepsilon^2)c_1 - \mu c_1^3
    \end{equation}
    The solution of \ \(\dot{y}=(\lambda +\alpha -\mu \varepsilon^2)y - \mu y^3\) \ is \ \(\underline{y}(t)=\sqrt{\frac{(r^2-\varepsilon^2)\exp\{2\mu r^2t\}}{\underline{K} + \exp\{2\mu r^2t\}}}\), for some \(\underline{K}\in\R\). We can apply the Comparison Lemma again because $d(t)$ is continuous and thus bounded; therefore, the function \(f(t,y):= (\lambda +\alpha -\mu \varepsilon^2)y - \mu y^3\) is locally Lipschitz in $y$ uniformly in $t$. We deduce that
    \[
    c_1(t)>\underline{y}(t)\ \ \ \forall t\geq T.
    \]
    In summary, we know that $c_1$ is bounded by two functions $\underline{y}(t)$ and $\bar{y}(t)$ that, after a certain time $T>0$, converge to $r$ as close as desired %and independently of the disturbance $d(t)$. 
    \begin{equation}
        \begin{array}{ccccc}
            \underline{y}(t) & < & c_1(t) & \leq & \bar{y}(t)  \\
            \downarrow & &  & & \downarrow \\
            \sqrt{r^2-\varepsilon^2} & < & \lim\limits_{t\rightarrow\infty}c_1(t) & \leq & r
        \end{array}
    \end{equation}
    meaning that $ c_1(t) $ converges to $r$ as fast as $\underline{y}$ and $\bar{y}$, which converge exponentially fast with rate $\mu\,r^2$. The convergence rates of Lemma~\ref{lem: conv to lead eigen} complete the proof.
\end{proof}

\begin{Corollary}\label{cor:GlobalEstability}
    Given the system \(\dot{z}=Az-(\mu\|z\|^2-\alpha)z\), where \(\mu,\alpha>0\) and \(A\in\R^N_{\geq0}\) is irreducible with leading eigenvalue \(\lambda>0\) and unitary leading eigenvector \(v\in\R^N_{>0}\); then the point \(\sqrt{(\lambda+\alpha)/\mu}\,v\in\R^N_{>0}\) is the only asymptotically stable equilibrium point in the positive orthant.
\end{Corollary}

The corollary summarizes the main mathematical result for the cost-to-go subcircuit. The lemmas we introduce next are supplementary results to help understand the previous propositions.

\subsubsection*{Technical Lemmas}

\begin{Lemma}\label{lem: b1 no zero}
    Let \(A\in\R^N_{\geq0}\) be irreducible and let \(\{v_1,\dots,v_N\}\) be a set of linearly independent generalized eigenvectors of \(A\) and with \(v_N>0\) being the leading eigenvector. Then each point \(z\) in \(\R^N_{\geq0}\smallsetminus\{\vectorzeros\}\) has a strictly positive component along \(v_N\); that is
    \[\forall z\in\R^N_{\geq0}\smallsetminus\{\vectorzeros\},\ \mbox{ then }\ \ z=\sum_{i=1}^Na_iv_i \ \ \mbox{ with } \ a_N>0.\]
\end{Lemma}
\begin{proof}
    By absurd, we assume it exists a point \(z\in\R^N_{\geq0}\smallsetminus\{\vectorzeros\}\) that is a linear combination of \(v_1,\dots,v_{N-1}\)
    \[ z = \sum_{i=1}^{N-1}b_iv_i \hspace{1cm} b_i\in\R\]
    Let \(w\) be the left eigenvector of \(A\), corresponding to the leading eigenvalue of \(A\); we know that $w>0$. 
    Since \(A\) is irreducible, the leading eigenvalue is simple, and by lemma~\ref{lem: orth eigenvect} we know that \(w^\top v_j=0\ \) \(\forall j\in\{1,\dots,N-1\}\) and therefore
    \[w^\top \left(\sum_{i=1}^{N-1}b_iv_i\right) = \sum_{i=1}^{N-1}b_iw^\top v_i =0 \]
    This is a contradiction because each component of \(w\) is strictly positive (due to \(A\) being irreducible). Because \(x\) must have at least one non-zero component, \(w^\top x\neq\vectorzeros\).
\end{proof}

\begin{Lemma}\label{lem: orth eigenvect}
    Let \(A\in\R^{N\times N}\) and let \(\{\lambda_1,\dots,\lambda_N\}\) be the set of its not necessarily distinct eigenvalues. We denote by \(\{v_1,\dots,v_N\}\) (and by \(\{w_1,\dots,w_N\}\)) some sets of linearly independent right (and left) generalized eigenvectors corresponding to these eigenvalues; meaning 
    \[\begin{array}{ccl}
        Av_i=\lambda_iv_i & w_i^\top A = \lambda_iw_i^\top & \mbox{left and right eigenvectors} \\
        Av_i=\lambda_iv_i + v_{i-1} & w_i^\top A = \lambda_iw^\top + w_{i-1} & \mbox{left and right generalised eigenvectors}
    \end{array}\]
    Then \(w_j^\top v_i=0\) for all vectors \(v_i, w_j\) corresponding to different eigenvalues.
\end{Lemma}
\begin{proof}
    Let \(\{v_1,\dots,v_n\}\) with \(n<N\) be a set of generalized eigenvectors of \(A\) with eigenvalue \(\lambda\), and let \(\{w_1,\dots,w_m\}\) with \(m<N\) be a set of left generalized eigenvectors of \(A\) with eigenvalue \(\gamma\neq\lambda\) such that
    \[\begin{array}{c|cl}
        Av_1=\lambda v_1 & w_1^\top A = \gamma w_1^\top & \\
        Av_i=\lambda v_i + v_{i-1} \ & w_i^\top A = \gamma w_i^\top + w_{i-1} &\ \ \ \forall i\in\{2,\dots,m\}
    \end{array}\]
    In the first place, we prove it for the eigenvectors \(v_1, w_1\):
    \[ w_1^\top A v_1 = \left\{\begin{array}{r}
        = w_1^\top \lambda v_1 \\
        = \gamma w_1^\top v_1 
    \end{array}\right. \Rightarrow\ \ (\lambda-\gamma)w_1^\top v_1 = 0 \ \Rightarrow\ w_1^\top v_1 = 0\]
    Next, can prove by induction that \(w_1^\top v_i=0\) for all \(i\in\{2,\dots,N\}\) (the generalized right eigenvectors). The base case is \(w_1^\top v_1\); to prove the induction step we assume it is true for some \(i<n\) and we see that
    \[ w_1^\top A v_{i+1} = \left\{\begin{array}{l}
        = w_1^\top(\lambda v_{i+1} + v_i) \\
        = \gamma w_1^\top v_{i+1} 
    \end{array}\right. \Rightarrow\ \ (\lambda-\gamma)w_1^\top v_{i+1} + \cancel{w_1^\top v_i} = 0 \ \Rightarrow\ w_1^\top v_{i+1} = 0\]
    The proof that \(w_j^\top v_1=0\ \ \forall j\in\{2,\dots,m\}\) is analogous.\\
    
    Now we prove it for the first generalized left eigenvector: 
    \begin{equation}\label{aux: 1}
        w_2^\top v_i = \left\{\begin{array}{r}
        = w_2^\top(\lambda v_i + v_{i-1}) \\
        = (\gamma w_2^\top + w_{1}^\top)v_i 
        \end{array}\right. \Rightarrow\ \ (\lambda-\gamma)w_2^\top v_i - w_{2}^\top v_{i-1} =0 
    \end{equation}
    We can prove by induction on \(i\) that the product is zero for all \(i\in\{2,\dots,n\}\). For \(i=1\) is done, for \(i=2\) we obtain in equation~\eqref{aux: 1} that \((\lambda-\gamma)w_2^\top v_2-\cancel{w_2^\top v_1}=0\Rightarrow w_2^\top v_2=0\). In general, assuming it is true that \(w_2^\top v_{i-1} =0\), we just need to substitute in~\eqref{aux: 1} to obtain the same result. We can repeat the same to prove \(w_j^\top v_2 = 0 \ \forall j\in\{2,\dots,m\}\).\\
    
    Finally, we apply induction on \(i,j\) simultaneously. Fixing two generalized eigenvectors \(w_j,v_i\), we assume that \(w_j^\top v_k=0\) for any generalized right eigenvector \(v_k\), and that \(w_k^\top v_i = 0\) for any generalized left eigenvector \(w_k\). Then
    \[ w_{j+1}^\top A v_{i+1} = \left\{\begin{array}{r}
        = w_{j+1}^\top(\lambda v_{i+1} + v_i) \\
        = (\gamma w_{j+1}^\top + w_j^\top)v_{i+1} 
    \end{array}\right. \Rightarrow\ \ (\lambda-\gamma)w_{j+1}^\top v_{i+1} + \cancel{w_{j+1}^\top v_i} - \cancel{w_j^\top v_{i+1}} = 0\]
    \[ \Rightarrow\ w_{j+1}^\top v_{i+1} = 0 \]    
\end{proof}

\begin{Lemma}\label{lem: theta}
    Given \(\lambda,\gamma\in\C\) and the set of differential equations
    \[ \left\{
    \begin{array}{rl}
        \dot{\theta}_m &= (\gamma-\lambda)\theta_m  \\
        \dot{\theta}_{i} &= (\gamma-\lambda)\theta_i + \theta_{i+1} \hspace{1cm} \forall i\in\{1,\dots,m-1\},
    \end{array}\right. \]
    the solution is \[ \left\{ \begin{array}{rl}
        \theta_m(t) = & C_m\, e^{(\gamma-\lambda)t} \\
        \theta_{m-k}(t) = & \left(\frac{t^{k}}{k!}C_m + \frac{t^{k-1}}{(k-1)!}\,C_{m-1} + \dots + C_{m-k} \right)\, e^{(\gamma-\lambda)t} \ \ \ \forall k\in\{1,\dots,m-1\}
    \end{array} \right. \]
    for some \(C_m,C_{m-1},\dots,C_{1}\in\R\).
\end{Lemma}

\begin{proof}
    We prove it by induction in \(k\). The case base for \(k=0\) is the equation \(\dot{\theta}_m = (\gamma-\lambda)\theta_m\). Its solution is
    \[ \theta(t) = C_m\,e^{(\gamma-\lambda)t} \]
    for some constant \(C_m\in\R\).

    In the induction step, we assume it is true for some \(k<m\) that \linebreak
    \(\theta_{m-k}(t) = \sum\limits_{l=0}^{m-k}\frac{t^{k-l}}{(k-l)!}C_{m-l}\, e^{(\gamma-\lambda)t}\), and want to find the solution for \(\theta_{m-(k+1)}\). 

\begin{align}
    \dot{\theta}_{m-(k+1)} = & (\gamma - \lambda)\theta_{m-(k+1)} + \theta_{m-k} \nonumber \\
    = &  (\gamma-\lambda)\theta_{m-k} + \sum_{l=0}^{m-k}\frac{t^{k-l}}{(k-l)!}C_{m-l}\, e^{(\gamma-\lambda)t}. \nonumber \\
    = & (\gamma-\lambda)\theta_{m-(k+1)} + \left(\frac{t^{k}}{k!}C_m + \frac{t^{k-1}}{(k-1)!}\,C_{m-1} + \dots + C_{m-k} \right) e^{(\gamma-\lambda)t} \label{eq:theta appendix}
\end{align}
We can solve it by the variation of constants method:
\begin{itemize}
    \item The solution of the homogeneous equation \(\dot{\theta} = (\gamma-\lambda)\theta\) is 
    \[ \theta(t) = D\,e^{(\gamma-\lambda)t} \] for some \(D\in\R\).
    \item To calculate the value of \(D\) we derivate the above equation assuming \(D\) is not constant:
    \[\dot{\theta} = \dot{D}e^{(\gamma-\lambda)t} + D(\gamma-\lambda)e^{(\gamma-\lambda)t}\]
    and force it to solve \eqref{eq:theta appendix}.
    \[ \dot{D}e^{(\gamma-\lambda)t} + \cancel{D(\gamma-\lambda)e^{(\gamma-\lambda)t}} = \cancel{(\gamma-\lambda)\theta} + \sum_{l=0}^{m-k}\frac{t^{k-l}}{(k-l)!}C_{m-l}\,e^{(\gamma-\lambda)t}  \]
    \item Solving \(D\) we obtain 
    \[\dot{D} = \frac{t^{k}}{k!}C_m + \frac{t^{k-1}}{(k-1)!}\,C_{m-1} + \dots + C_{m-k} \]
    \[ D = \frac{t^{k+1}}{(k+1)!}C_m + \frac{t^{k}}{k!}\,C_{m-1} + \dots + t\,C_{m-k} + C_{m-k-1} \]
    for some \(C_{m-(k+1)}\in\R\) and in consequence
    \[ \theta_{m-(k+1)}(t) = D\,e^{(\gamma-\lambda)t} = \left(\frac{t^{k+1}}{(k+1)!}C_m + \frac{t^{k}}{k!}\,C_{m-1} + \dots + C_{m-(k+1)}\right) e^{(\gamma-\lambda)t}\]
\end{itemize}
\end{proof}

\subsection*{Properties of the winner-take-all subcircuit}\label{Appendix B}
The winner-take-all (WTA) subcircuit represents a set of neurons where only the neuron that receives the strongest input remains active, while the others become inactive. We propose a dynamic system where each component \(y_i\) represents the activity of a neuron that receives an input \(u_i\). 
\begin{equation}\label{eq:appen_wta}
    \dot{y} = y\odot(\alpha u-\|y\|^2)
\end{equation}
where \(\alpha>0\), \(u=(u_1,\dots,u_N)\in\R^N_{\geq0}\) and \(\odot\) is the elementwise product. Note that equation~\eqref{eq:appen_wta} is a vectorial version of system~(5) of the main text. 
We will prove that the system converges towards an equilibrium point where the only non-zero component \(y_i\) corresponds to the one component with the largest input \(u_i\).\\

As in the cost-to-go circuit, we are interested in the study of the positive orthant. If we take a point \(y\in\R^N_{\geq0}\) with \(y_i=0\) for a certain \(i\in\{1,\dots,N\}\), we can see that \(\dot{y}_i=0\). This point is on the border of the positive orthant; thus, Nagumo's theorem ensures \(\R^N_{\geq0}\) is forward invariant for the dynamics of \eqref{eq:appen_wta}.

The equilibrium points of \eqref{eq:appen_wta} depend on the input \(u\in\R^N_{\geq0}\). We describe them in the next proposition:
\begin{Proposition}\label{prop:app eq points wta}
    Let \(u\in\R_{\geq0}^N\).
    \begin{itemize}
        \item If \(u_i\neq u_j\ \ \forall i,j\in\{1,\dots,N\}\), then non-trivial equilibrium points of the system~\eqref{eq:appen_wta} are
        \begin{equation}\label{eq:append_WTAeqPoint}
            y^*=(0,\dots,0,\ \sqrt{\alpha\,u_i},\ 0,\dots,0)\ \ \ \ \forall i\in\{1,\dots,N\}
        \end{equation}

        \item If $u$ has \(m\leq N\) components that are equal to each other (without loss of generality, we assume them to be the first \(m\) components \(u_1=u_2=\dots=u_m=:\bar{u}\)); then all the points 
        \[y^*=(y_1,y_2,\dots,y_m,0,\dots,0)\]
        such that \(\|y^*\|=\sqrt{\alpha\bar{u}}\) are equilibrium points of~\eqref{eq:appen_wta}.
    \end{itemize}  
\end{Proposition}
\begin{proof}
    Looking at equation~\eqref{eq:appen_wta} component by component:
    \begin{equation}\label{eq:append_eqPointCond}
        \dot{y}=0\ \ \Leftrightarrow\left\{\begin{array}{rcl}
            0 &=& (\alpha\,u_1-\|y\|^2)y_1 \\
            0 &=& (\alpha\,u_2-\|y\|^2)y_2 \\
             &\vdots& \\
            0 &=& (\alpha\,u_m-\|y\|^2)y_m \\
            0 &=& (\alpha\,u_{m+1}-\|y\|^2)y_{m+1} \\
             &\vdots& \\
            0 &=& (\alpha\,u_N-\|y\|^2)y_N 
        \end{array} \right.\ \Leftrightarrow\ \begin{array}{l}
            \alpha\,u_i=\|y\|^2 \mbox{ \ or \ } y_i=0 \\
            \forall i\in\{1,\dots,N\}
        \end{array}
    \end{equation}
    
    If \(u_i\neq u_j\ \forall i\neq j\), there can only be one component of \(u\) equal to \(\mu\|y\|^2\) and the other components must be zero. Thus, the equilibrium point is \((0,\dots,0,y_i,0,\dots,0)\), where \(y_i=\|y\|=\sqrt{\alpha\,u_i}\). This proves the first part of the proposition.

    By the same reasoning, if \(u_1=u_2=\dots=u_m=\mu\|y\|^2\), then the other components \(y_{m+1},\dots,y_N\) must be zero, and the equilibrium points are all the points \((y_1,\dots,y_m,0,\dots,0)\) such that \(\|y\|=\sqrt{\alpha\,\bar{u}}\).
\end{proof}

Note that when the input $u$ has non-equal components, there are $N$ non-trivial equilibrium points in the positive orthant. Each equilibrium point represents one neuron active, the neuron's victory in the competition against the others. When there are two or more components that receive the same input, proposition~\ref{prop:app eq points wta} says there are infinite equilibrium states where more than one neuron will remain active, and system \eqref{eq:appen_wta} fails to represent a winner-take-all neuron competition with one single winner.

We present now a closed-form solution for system~\eqref{eq:appen_wta}

\begin{Proposition}\label{prop: WTA solution}
    Let \(y\in\mathcal{C}^1(\R^N)\), \(u\in\R^N\), \(\mu>0\) and let \(\|\cdot\|\) be de Euclidean norm of in \(\R^N\). Then, if \(y(0)\in\R^N_{\geq0}\) the solution of \(\dot{y}=y\odot(\alpha\,u-\|y\|^2)\) is
    \begin{equation}\label{eq:wta solution}
        y_i(t) = \frac{y_i(0)e^{\alpha u_i\,t}}{\sqrt{1+ \sum_{j=1}^Ny^2_j(0)b_j(t)}} \hspace{1.5cm} \forall i\in\{1,\dots,N\} 
    \end{equation}
    where
    \[ b_j(t) := \left\{ \begin{array}{ll}
        \frac{e^{2\alpha u_j\,t}-1}{\alpha u_j} & \mbox{if }\ u_j\neq0 \\
        2\, t & \mbox{if }\ u_j=0 
    \end{array}\right.\]
\end{Proposition}

\begin{proof}
    First we use a change of variables
    \begin{equation} \label{eq: R and y}
        R(t) := \|y\|^2 \hspace{1cm} w_i(t):=y_i^2
    \end{equation}
    The positive orthant is forward invariant; thus, given a positive initial condition $w_i(t)>0 \ \ \forall t>0$. 
    \[ \begin{aligned}
     & \dot{w}_i = 2y_i\dot{y_i} = 2w_i(\alpha u_i- R) \\
     \Rightarrow \ & \frac{\dot{w_i}}{w_i} = 2\alpha\,u_i-2 R(t) \\
     \Rightarrow \ & \frac{\dd}{\dd t}\log w_i = 2\alpha\,u_i-2 R(t)
    \end{aligned}\]
    Integrating between $0$ and $t$ and exponentiating
    \begin{align}
        & \log w_i(t)-\log w_i(0) = 2\alpha u_i\,t - 2\int_0^tR(s)ds \nonumber\\
        \Rightarrow\ \ & w_i(t) = w_i(0)e^{2\alpha u_i\,t}\exp\left\{-2\int_0^tR(s)ds\right\} \nonumber \\
        \Rightarrow\ \ & w_i(t) = w_i(0)e^{2\alpha u_i\,t}\,q(t) \label{eq: aux y}
    \end{align}
    Where we defined \(q(t):= \exp\left\{-2\int_0^tR(s)ds\right\}\). Note that since $R$ is the same in every component, so is $q$, and we only need to calculate it once. Derivating $q$:
    \[
        \dot{q}(t)\ \ = -2 R(t)q(t) \ \ \ = -2\left(\sum_{j=1}^N w_j\right)q \ \ \ \  = -2\sum_{j=1}^Nw_j(0)e^{2\alpha u_j\,t}\,q^2
    \]
    Defining \(A(t) := 2\sum_{j=1}^N w_j(0)e^{2\alpha u_j\,t} \) we obtain
    \begin{equation*}%\label{eq: q}
        \dot{q} = -A(t)q(t)^2
    \end{equation*}
    Because $q>0$ we can solve as a separable equation, integrating again between $t$ and $0$
    \begin{equation}\label{eq: solving q}
        -\frac{\dot{q}}{q^2} = A(t)\ \ \ \Rightarrow\ \ \ \frac{1}{q(t)}-\frac{1}{q(0)}=\int_0^tA(s)ds
    \end{equation}
    We solve first the integral of $A$:
    \[
    \int_0^tA(s)ds = 2\sum_{j=1}^Nw_j(0)\int_0^te^{2\alpha u_j\,s}ds = \sum_{j=1}^Nw_j(0)b_j(t)
    \]
    where
    \begin{equation}\label{eq:b_j}
    b_j(t) = \left\{\begin{array}{ll}
        \frac{e^{2\alpha u_j\,t}-1}{\alpha u_j} & \mbox{ when }\ u_j\neq0 \\
         2\,t & \mbox{ when }\ u_j=0.
    \end{array}\right.
    \end{equation}
    Substituting in \eqref{eq: solving q} and knowing $q(0)=1$
    \begin{equation*}
        \frac{1}{q} = \frac{1}{q(0)} + \int_0^tA(s)ds \ \ \ \Rightarrow\ \ \ q(t) = \frac{1}{1+\sum_{j=1}^Nw_j(0)b_j(t)}
    \end{equation*}
    Finally, we substitute in \eqref{eq: aux y} to obtain:
    \begin{equation*}
        w_i(t) = w_i(0)e^{2\alpha u_i\,t}\frac{1}{1+\sum_{j=1}^Nw_j(0)b_j(t)}
    \end{equation*}
    Because the positive orthant is forward invariant under this dynamic system, we only get the positive solution
    \begin{equation}
        y_i(t) = y_i(0)e^{\alpha u_i\,t}\frac{1}{\sqrt{1+\sum_{j=1}^Ny^2_j(0)b_j(t)}}
    \end{equation}
\end{proof}

\begin{Corollary}
    Given \(u\in\R_{>0}^N\) with \(u_i>u_j\) for any other $j\neq i$ and given \(y\) a solution of \eqref{eq:appen_wta}, then
    \[
    \lim_{t\rightarrow\infty}y(t) =\ \ y^*=(0,\dots,0,\ \sqrt{\alpha\,u_i},\ 0,\dots,0)
    \]
    and converges exponentially fast with rate 
    \[
    \min\{\ \alpha|u_i-u_j|\ :i\neq j\}
    \]
    
\end{Corollary}
\begin{proof}
    Each component \(y_j\) follows Eq.~\eqref{eq:wta solution}. Thus
    \[
    \lim_{t\rightarrow\infty}y_j(t) = \lim_{t\rightarrow\infty} \frac{y_j(0)e^{\alpha u_j\,t}}{\sqrt{1 +\sum_{k=1}^N y_k^2(0)\,\frac{e^{2\alpha u_k\,t}-1}{\alpha u_k}}} =
    \]
    \[
    = \lim_{t\rightarrow\infty}\frac{y_j(0)e^{\alpha(u_j-u_i)\,t}}{\sqrt{\sum_{k=1}^N y_k^2(0)\,\frac{e^{2\alpha(u_k-u_i)\,t}}{\alpha u_k}}}
    \]
    The denominator converges to \(\sqrt{\,y_i^2(0)/(\alpha u_i)}\); while the numerator converges to zero for all \(j\neq i\) and to \(y_i(0)\) otherwise.
\end{proof}